\documentclass[twocolumn]{aastex631}

\newcommand{\Msun}{{\rm M_{\odot}}}
\newcommand{\Lsun}{{\rm L_{\odot}}}
\newcommand{\mpc}{\, {\rm Mpc}}

\newcommand{\pc}{\, {\rm pc}}
\newcommand{\K}{\, {\rm K}}
\newcommand{\kmps}{\, {\rm km \, s^{-1}}}

\newcommand{\Ratio}{R_{\rm 21}}

\accepted{October 30, 2026}

\begin{document}

\title{ALMA-FACTS I: The Fundamental CO $J$=1-0 Transition Survey}
\shorttitle{ALMA-FACTS I}
\shortauthors{Koda et al.}

\correspondingauthor{Jin Koda}
\email{jin.koda@stonybrook.edu}

\author[0000-0002-8762-7863]{Jin Koda}
\affiliation{Department of Physics and Astronomy, Stony Brook University, Stony Brook, NY 11794-3800, USA}

\author[0000-0002-1639-1515]{Fumi Egusa}
\affiliation{Institute of Astronomy, Graduate School of Science, The University of Tokyo, 2-21-1 Osawa, Mitaka, Tokyo 181-0015, Japan}

\author[0000-0002-0465-5421]{Akihiko Hirota}
\affiliation{National Astronomical Observatory of Japan, Los Abedules 3085 Office 701, Vitacura, Santiago 763 0414, Chile}
\affiliation{Joint ALMA Observatory, Alonso de C\'ordova 3107, Vitacura, Santiago 763 0355, Chile}

\author[0009-0007-2493-0973]{Shinya Komugi}
\affiliation{Division of Liberal Arts, Kogakuin University, 2665-1 Nakano-cho, Hachioji, Tokyo 192-0015, Japan}

\author[0000-0001-8254-6768]{Amanda M Lee}
\affiliation{Department of Physics and Astronomy, Stony Brook University, Stony Brook, NY 11794-3800, USA}

\author[0000-0002-8868-1255]{Fumiya Maeda}
\affiliation{Research Center for Physics and Mathematics, Osaka Electro-Communication University, 18-8 Hatsucho, Neyagawa, Osaka, 572-8530, Japan}

\author[0000-0002-0588-5595]{Tsuyoshi Sawada}
\affiliation{National Astronomical Observatory of Japan, Los Abedules 3085 Office 701, Vitacura, Santiago 763 0414, Chile}
\affiliation{Joint ALMA Observatory, Alonso de C\'ordova 3107, Vitacura, Santiago 763 0355, Chile}

\begin{abstract}
We present an overview of the FundAmental CO(1-0) Transition Survey (FACTS) of 12 nearby spiral galaxies at $\lesssim 100\pc$ resolutions, using the Atacama Large Millimeter/submillimeter Array (ALMA).
FACTS is designed to complement the CO(2-1) survey (PHANGS: the Physics at High Angular resolution in Nearby GalaxieS), to investigate the evolution of molecular gas physical conditions, using the CO 2-1/1-0 ratio ($R_{21}$), as a function of galactic structure, galactic dynamics, and star formation activity, and to clarify the limitations of the excited CO(2-1) transition as a tracer of molecular gas mass.
The sample is an overlap of three keystone galaxy surveys, ALMA PHANGS, Spitzer SINGS (Spitzer Infrared Nearby Galaxies Survey), and Herschel KINGFISH (Key Insights on Nearby Galaxies: a Far-Infrared Survey with Herschel), which ensure abundant ancillary data for comparisons.
The companion papers have already shown the systematic variations of $R_{21}$ as a function of galactic structures \citep{Komugi:2025a, Lee:2026a},
urging caution on a blind use of the CO(2-1) emission as the molecular mass tracer, and suggesting the importance of galactic dynamics as a driver of molecular gas evolution and star formation in galaxies.
This paper summarizes the survey and data reduction of the ALMA data.
We qualitatively compare the CO(1-0) maps with the PAH emissions, which often illuminates the presence of gas although it does not trace the molecular gas mass.
Their morphological similarities and differences can be explained with the different excitation mechanisms, suggesting that the final CO(1-0) data are consistent with what we expect from the astrophysical considerations.
\end{abstract}


\section{Introduction} \label{sec:intro}

The CO($J$=1-0) line emission has been the yardstick for the observations and calibrations of molecular gas in the Milky Way (MW) and nearby galaxies \citep[e.g., ][]{Scoville:1987a, Fukui:2010a, Heyer:2015a}.
Recently, this fundamental transition is being substituted by the higher excitation transition CO(2-1) on an assumption of a constant CO $J$=2-1/$J$=1-0 line ratio ($R_{21}$) \citep{Leroy:2009b, Saintonge:2018a, Leroy:2021b}.
CO(2-1) is a practical choice for large galaxy surveys since it is much easier to detect with existing instruments.
However, earlier studies have reported systematic variations of $R_{21}$, by about a factor of 2, among Galactic molecular clouds \citep[e.g., higher $R_{21}$ in star-forming clouds; ][]{Sakamoto:1994a, Sakamoto:1997c, Hasegawa:1997a} and within galaxies \citep[along their radial directions and through spiral arms; ][]{Oka:1996a, Sakamoto:1997c, Sawada:2001a, Crosthwaite:2002a, Koda:2012a, Koda:2020a}.
The systematic changes have theoretical support \citep[e.g, ][]{Scoville:1974a, Goldreich:1974a, Goldsmith:1978a, vanderTak:2007a}, and
it corresponds to a factor of 2-3 changes in volume density  $n_{\rm H_2}$ and/or kinetic temperature $T_{\rm k}$ \citep{Koda:2012a, Koda:2020a, Koda:2025a}.

Such systematic variations can directly impact spatially-resolved studies of star formation (SF), e.g., the Kennicutt-Schmidt relation \citep{Kennicutt:1998a, Kennicutt:2012a},
as $R_{21}$ can increase along this relation from low to high gas density/star-forming regions \citep[e.g., ][]{Liu:2011a, Koda:2012a, Momose:2013a, Yajima:2021a, Samboco:2026a}.
Of course, SF is not the only controlling factor, as $R_{21}$ depends on multiple parameters (e.g., $n_{\rm H_2}$, $T_{\rm k}$), which can change even \textit{before}, as well as \textit{after}, SF \citep{Koda:2012a}.
Therefore, it is important to characterize the $R_{21}$ variations within galaxies.
In addition, the CO(1-0) and CO(2-1) are the only two lines significantly detectable from the \textit{bulk} molecular gas in molecular clouds over galactic disks.
Therefore, $R_{21}$ is the most viable tool for mapping the physical state of the \textit{bulk} molecular gas across large galactic disks.

Recent high-resolution analyses with ALMA confirmed the systematic variations of $R_{21}$ in individual galaxies
\citep{Egusa:2022a, Maeda:2022a, denBrok:2023a, Koda:2025a}.
In particular, the barred spiral galaxy M83 unambiguously shows that $R_{21}$ increases in the bar and spiral arm structures, and around star-forming regions \citep{Koda:2025a}.
The next step is to characterize the $R_{21}$ variations in a sample of galaxies.

Previous $R_{21}$ surveys encountered difficulties in calibration and imaging.
The single-dish surveys suffered from large random and systematic uncertainties  \citep{Yajima:2021a, denBrok:2021a, Leroy:2022a}.
The data from the ALMA Compact Array (ACA) are also used \citep{denBrok:2025a}, but it concluded that $R_{21}$ variations would be negligible compared to other uncertainties.
Indeed, spatial variations are unclear in the $R_{21}$ maps by \citet[][ their Figure 7]{denBrok:2025a}.
This is potentially due to shortfall in the CASA imaging software \citep{CASATeam:2022a, Koda:2023a},
although their conclusions may stem from large spatial smoothing or sampling.
In fact, M83 shows clear $R_{21}$ variations in the ALMA single dish data \citep{Koda:2020a} and full data \citep[single dish+ACA+Main arrays; ][]{Koda:2025a} -- the latter imaged using the Multichannel Image Reconstruction, Image Analysis, and Display (MIRIAD) package \citep{Sault:1995a, Sault:1996a}.
The variations correlate with galactic structures and star formation activity \citep{Koda:2025a} as expected from the Galactic observations and theory (referenced above), and such spatial correlations are difficult to generate as artifacts in imaging.

In this paper, we introduce the ALMA FundAmental CO(1-0) Transition Survey (ALMA-FACTS), the new ALMA CO(1-0) survey of nearby galaxies.
Combined with the archival CO(2-1) data from the PHANGS-ALMA survey, we can analyze $R_{21}$ at the highest accuracy ever achieved as a survey of galaxies.
We will study systematic variations of $R_{21}$ across the galactic disks, in spiral arms and interarm regions, bars, and from the centers to disks within/among galaxies.
We will also assess the capabilities and limitations of CO(2-1) with respect to CO(1-0), as CO(2-1) is becoming a new standard as a tracer of the bulk molecular gas.
This paper describes the survey design and data reduction.
Early results are published in our separate papers \citep{Komugi:2025a, Lee:2026a}.
They have already revealed that $R_{21}$ indeed varies as a function of galactic structures and star formation activity.

\begin{deluxetable*}{ccccccccccccc}
\tablecaption{Target Galaxies\label{tab:targets}}
\tablehead{
\colhead{(1)}	& 	\colhead{(2)}	& 	\colhead{(3)}	& 	\colhead{(4)}	& 	\colhead{(5)}	& 	\colhead{(6)}	& 	\colhead{(7)}	& 	\colhead{(8)}	& 	\colhead{(9)}	& 	\colhead{(10)}	& 	\colhead{(11)}	& 	\colhead{(12)}	& 	\colhead{(13)} \\
NGC	& 	Type	& 	d	& 	$v_{\rm hel}$	& 	$m_{\rm V}$	& 	$m_{\rm Ks}$	& 	$A_{\rm v}$	& 	$D_{25}^0$	& 	incli	& 	P.A.	& 	\colhead{$\log M_{\star}$}	& 	\colhead{$\log L_{\rm TIR}$}	& 	\colhead{SFR}	\\
\colhead{}	& 	\colhead{}	& 	\colhead{($\mpc$)}	& 	\colhead{($\kmps$)}	& 	\colhead{(mag)}	& 	\colhead{(mag)}	& 	\colhead{(mag)}	& 	\colhead{(arcmin)}	& 	\colhead{($\deg$)}	& 	\colhead{($\deg$)}	& 	\colhead{($\Msun$)}	& 	\colhead{($\Lsun$)}	& 	\colhead{($\Msun/\rm yr$)}
}
\startdata
 628	& 	SAc    	& 	 9.8 & 	655	&  	9.26 & 	8.63 & 	0.19	& 10.7	&  	19.8	&   20	 &    	9.56	& 	9.90	& 	0.68	\\
1097	& 	SBb    	& 	15.4 & 1262	& 	9.38 & 	8.01 & 	0.07	&  9.6	&  	54.8	&  133.9 &    	10.48	& 	10.65	& 	4.17	\\
1512	& 	SBa    	& 	12.6 & 	833	&  10.40 & 	9.25 & 	0.03	&  8.9	&  	68.3	&   65.2 &    	9.92	& 	9.58	& 	0.36	\\
3351	& 	SBb    	& 	9.33 & 	766	&  	9.58 & 	8.45 & 	0.08	&  7.6	&  	54.6	& 	10.7 &    	10.24	& 	9.91	& 	0.58	\\
3521	& 	SAbc  	& 	12.1 & 	797	&  	8.83 & 	7.56 & 	0.16	& 11.0	&  	60.0	&  162.8 &    	10.69	& 	10.54	& 	1.95	\\
3621	& 	SAd    	& 	6.55 & 	730	&  	9.37 & 	8.36 & 	0.22	& 13.5	&  	67.6	&  161.7 &    	9.38	& 	9.90	& 	0.51	\\
3627	& 	SABb   	& 	9.38 & 	703	&  	8.75 & 	7.66 & 	0.09	&  9.3	&  	67.5	&  168.1 &    	10.49	& 	10.45	& 	1.70	\\
4254	& 	SAc    	& 	13.9 & 2399	&  	9.68 & 	8.71 & 	0.11	&  5.6	&  	20.1	&  	66	 &    	9.56	& 	10.59	& 	3.92	\\
4321	& 	SABbc  	& 	14.3 & 1570	&  	9.33 & 	8.37 & 	0.07	&  7.6	&  	24.0	&  	158	 &    	10.3	& 	10.54	& 	2.61	\\
4536	& 	SABbc  	& 	14.5 & 1802	&  10.31 & 	9.30 & 	0.05	&  7.6	&  	73.1	&  120.7 &    	9.44	& 	10.32	& 	2.17	\\
4579	& 	SABb   	& 	16.4 & 1680	&  	9.58 & 	8.27 & 	0.11	&  6.0	&  	41.9	& 	90.2 &    	10.02	& 	10.11	& 	1.10	\\
4826	& 	SAab   	& 	4.41 & 402	&  	8.47 & 	7.11 & 	0.11	& 10.5	&  	64.0	&  114.0 &    	9.94	& 	9.62	& 	0.26	\\
\enddata
\tablecomments{
(1) Galaxy name.
(2) Type from the Third Reference Catalog of Bright Galaxies \citep[RC3; ][]{deVaucouleurs:1991a} except for NGC 3521, which is classified as SABbc in RC3, but is re-classified as unbarred by \citet{Komugi:2025a} based on the successive literature.
(3) Distance \citep[compiled by ][]{Komugi:2025a}.
(4) Heliocentric velocity.
(5)(6) $V$ and $K_{\rm s}$-band magnitudes without extinction correction.
(7) Galactic extinction in $V$-band \citep{Schlafly:2011a}.
(8) Optical diameter after extinction correction \citep{deVaucouleurs:1991a}.
(9)(10) Inclination and position angle (P.A.) \citep[compiled by ][]{Komugi:2025a}.
(11)-(13) Stellar mass, total infrared luminosity, and star formation rate \citep{Kennicutt:2011a}.
}
\end{deluxetable*}

\section{The Sample}\label{sec:sample}

\begin{figure*}[h]
\plotone{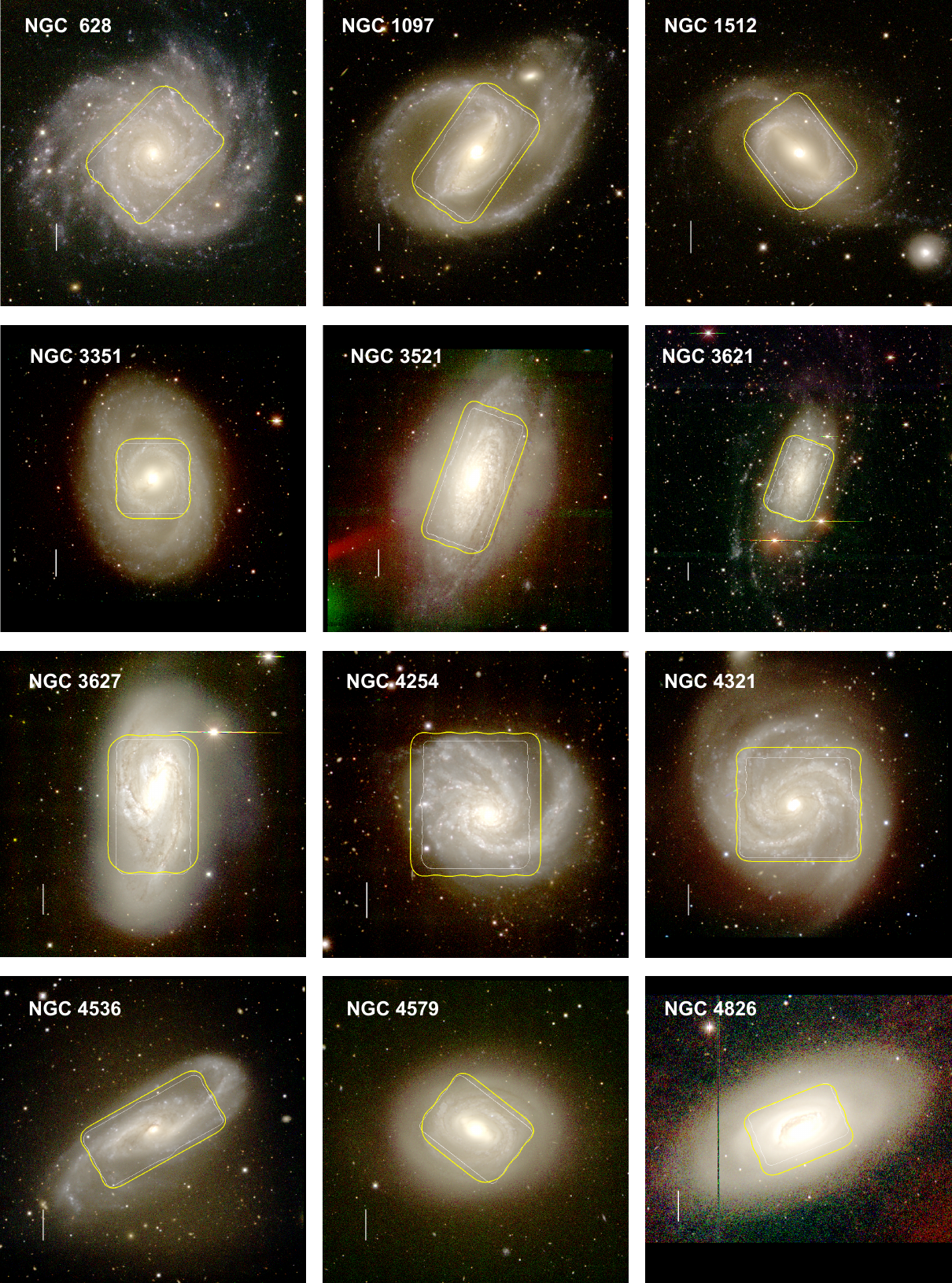}
\caption{Optical BVR images of the FACTS galaxies with the images from the Spitzer Infrared Nearby Galaxies Survey \citep[SINGS; ][]{Kennicutt:2003a}.
The absolute flux scales are calibrated with the galaxy photometry in \citet{Dale:2017a}.
The yellow and white contours trace the fields of view of the ALMA CO(1-0) and CO(2-1) data, respectively.
The white vertical bar in each panel is 1'.
\label{fig:fov}}
\end{figure*}

The FACTS observes 12 nearby spiral galaxies in CO(1-0) (Table \ref{tab:targets}).
Figure \ref{fig:fov} shows their optical images.
This sample is a complete set of all 12 galaxies, excluding NGC4569, that were observed in the ALMA-PHANGS \citep{Leroy:2021b}, Spitzer SINGS \citep{Kennicutt:2003a}, and Herschel KINGFISH surveys \citep{Kennicutt:2011a}.
NGC4569 is excluded because its CO(1-0) frequency shifts into a considerably lower transmission part in ALMA Band 3 due to its negative velocity.
These historic surveys provide enormously rich ancillary data at virtually all wavelengths.

This selection practically removes galaxies of small angular sizes from the PHANGS sample, and thus, removes relatively distant $\gtrsim 15\mpc$ galaxies, or small dwarf-like galaxies.
The sample covers the full range of SF activity expected in normal spiral galaxies (based on IR luminosity $L_{\rm IR}$ and star formation rate {\it SFR}; Table \ref{tab:targets}).
It also covers a range of dynamical environments: spiral arms (from Sa to Sd types), barred and non-barred galaxies (SA and SB types).

The FACTS observes the same spatial extent of each galaxy in CO(1-0) as in PHANGS CO(2-1), to study the systematic variations of $\Ratio$.
Figure \ref{fig:fov} shows the fields of view in CO(1-0) and CO(2-1) in yellow and white contours, respectively.
They cover the inner disks of the galaxies, within about half the optical radii.

\begin{figure}[h]
\includegraphics[width=0.48\textwidth]{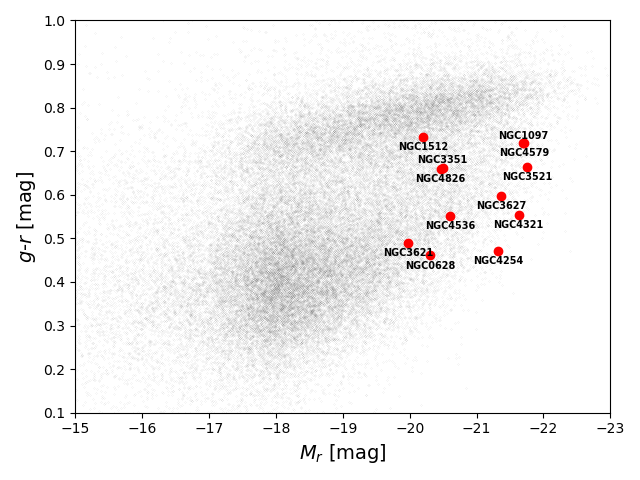}
\caption{12 FACTS galaxies in the SDSS $g$-$r$ vs $M_{r}$ color-magnitude diagram (red points).
The SDSS low-redshift sample \citep{Blanton:2005a} is also plotted as reference (black),
which is selected in a distance range of 10-150~Mpc from redshift in an assumption of the Hubble constant of $70\,{\rm \kmps\,Mpc^{-1}}$.
The absolute magnitude $M_{r}$ is calculated from the apparent magnitude $r$.
The color and magnitude of the FACTS galaxies are from \citet{Dale:2017a}.
For NGC~1097, 1512, and 3621, \citet{Dale:2017a} do not list the SDSS $g$ and $r$ magnitudes, but list the $B$ and $R$ magnitudes from the Cerro Tololo Inter-American Observatory (CTIO) 1.5~m telescope.
Hence, we made conversions with the conversion equations of $r=R+0.10$ and $g$-$r=0.61*(B-R)+0.15$, which are derived by fitting with the rest of galaxies with $B<-16$ and $-0.1<r$-$R<0.3$.
Both equations show a scatter of $\pm$0.06~mag, which is negligible for our purpose.
}
\label{fig:cmd}
\end{figure}

The FACTS galaxies are mostly on the main sequence of star-forming galaxies.
Figure \ref{fig:cmd} shows their locations on a color-magnitude diagram (CMD).
We use the $g$-$r$ color and absolute magnitude $M_{\rm r}$ in $r$-band from the Sloan Digital Sky Survey (SDSS). 
The $g$-$r$ and $M_{\rm r}$ for the FACTS galaxies are from \citet{Dale:2017a}.
The background (black points) are the SDSS low-redshift sample \citep{Blanton:2005a, Adelman-McCarthy:2008a, Padmanabhan:2008a}.
They show two sequences, often referred as the ``red sequence", which is the linear feature running diagonally in $g$-$r\gtrsim 0.6$,
and the ``blue cloud"  in $g$-$r\lesssim 0.6$, which shows a broader sequence diagonally with a concentration toward fainter magnitude side.
The galaxies in the blue cloud are blue because of recent star formation.
When the color and magnitude are translated to star formation rate and stellar mass, the blue cloud galaxies form the ``main sequence" of star-forming galaxies, where the FACTS galaxies reside.

\subsection{Ancillary Data }\label{sec:ancillary}

For comparisons, we use the archival 8$\mu$m images from the Spitzer Nearby Galaxy Survey \citep[SINGS; ][]{Kennicutt:2003a}.
These images contain multiple emission lines from Polycyclic Aromatic Hydrocarbon (PAH) molecules and trace photo-dissociation regions.

The optical images are also distributed by the SINGS team.
They include images in 4 broad bands (B, V, R, and I) and H$\alpha$ narrow band.
We derived astrometric solutions with astrometry.net \citep{Lang:2010a} and subtracted the  background sky with a plane fit.
Photometric zero points for the broad bands were calibrated using the total magnitudes of the galaxies by \citet{Dale:2017a}.
The zero points of the H$\alpha$ narrow band images are calculated to match the R-band surface brightnesses of the galaxies.

\section{Observations and Data Reduction} \label{sec:obsred}

The FACTS observed 12 nearby spiral galaxies in CO(1-0) with the 12m, 7m, and Total Power (TP) arrays of ALMA (\#2022.1.00360.S).
The allocated observing times were about 41, 215, and 460~hours with the 12m, 7m, and TP arrays, respectively.

We reduced and calibrated the data using the Common Astronomy Software Applications package \citep[CASA; ][]{CASATeam:2022a}
and imaged them with the Multichannel Image Reconstruction, Image Analysis, and Display package \citep[MIRIAD; ][]{Sault:1995a, Sault:1996a}.
The data reduction is discussed below, and the imaging is in Section \ref{sec:imaging}.
Additional discussions can be found in \citet{Koda:2020a, Koda:2023a, Koda:2025a}.

The CO(2-1) data for comparison were taken in the PHANGS survey \citep{Leroy:2021b}.
We reduce and image them in the same way as for CO(1-0).
While the rest of the data reduction is discussed in our separate papers \citep{Komugi:2025a, Lee:2026a},
we discuss the reduction of the TP-array part of the CO(2-1) data,
because some differences (on mosaic patterns and correction for atmospheric lines, specific to the CO(2-1) data) can be explained simpler if it is presented in tandem with the CO(1-0) data reduction.

\subsection{Total Power (TP) Array} \label{sec:redTP}

The CO(1-0) observations mapped the same areas as those of the PHANGS CO(2-1) survey.
For each galaxy, we obtained multiple executions of observations (namely, execution blocks, or EBs).
Table \ref{tab:TPparams} lists the number of EBs, $N_{\rm EB}$, and system temperature, $T_{\rm sys}$,
at the 10-90 percentiles for the durations of all EBs.
The ACA correlator was used to obtain spectra with band and channel widths of 500~MHz and 244~kHz
($1{,}300\kmps$ and $0.635\kmps$, respectively,  at the CO(1-0) frequency of 115.271~GHz).

We scanned each galaxy with the On-The-Fly (OTF) mapping technique.
We obtained the OTF maps only in one scan direction for all EBs.
Note that \citet{Koda:2023a} demonstrated that
the systematic noise along a scan can be reduced considerably by combining scans in orthogonal directions (e.g., RA and DEC directions).
This procedure does not require any additional observing time;
however unfortunately, we could not obtain the orthogonal scans due to an ALMA policy.

Individual spectra were calibrated in a standard way as for the ALMA data reduction pipeline.
After the calibration, they were resampled on a grid of pixel size $5.62\arcsec$
using the prolate spheroidal function with a support radius of 6 pixels \citep{Schwab:1980a, Schwab:1984a}.
The effective FWHM beam size after this regridding is $56.6\arcsec$
when it is fitted with a Gaussian beam pattern.

We generated separate data cubes for all EBs (namely, EB cubes).
The data from the four TP antennas are averaged in each EB.
Some of these cubes showed significantly higher noises due to bad weather and were removed.
While the flux scales were calibrated in the standard data reduction procedure,
we calculated the relative flux scales among the EB cubes to improve the calibration.
We calculated the flux ratios and errors of all of their pairs
and solved for the scales by inverting the design matrix.
The median of the relative flux scaling coefficients is normalized to 1.
In these calculations, the channel widths of the EB cubes, $\Delta v_{\rm calib}$,
are adjusted for each galaxy (see Table \ref{tab:TPparams}) to maintain good signal-to-noise ratios.
We used only $>10\sigma$ pixels.
This method does not use any particular EB as a reference
and distributes the errors among the scaling coefficients of all EBs.
The standard deviations of the normalized coefficients, $\sigma_{\rm scaling}$,
are presented in Table \ref{tab:TPparams}.
The derived scaling coefficients have small scatters of only $\sigma_{\rm scaling}=$1.0-3.7 \%
and typically 2-3 \% (Table \ref{tab:TPparams}).
The EB cubes of NGC~1512 showed lower signal-to-noise ratios,
which resulted in a poor determination of the scaling coefficients ($\sigma_{\rm scaling}=$5.9\%).
Hence, we did not apply the scaling coefficients for the NGC~1512 data.

The small $\sigma_{\rm scaling}$ demonstrates a high accuracy in flux calibration by the standard TP observations even before the relative scaling correction.
If this scatter is entirely from random errors, adding 10 EBs would bring the error down to $\lesssim 1\%$ ($\approx 2$-$3\%/\sqrt{10}$) in the standard reduction.
However, even when $\sigma_{\rm scaling}$ is from random errors, once it is drawn, it 
impacts on each EB systematically.
The relative flux scaling correction reduces this systematic error.
It also calibrates relative flux errors among tiles, when an object is observed with multiple mosaic tiles with small spatial overlaps (as is the case for some PHANGS CO(2-1) data; see Appendix \ref{sec:redTP21}).

Spectral baselines were subtracted with straight lines.
We converted the antenna temperature $T_{a}^*$ into the main beam temperature $T_{\rm mb}$
as $T_{\rm mb}=T_{a}^*/\eta_{\rm mb}$ using a main beam efficiency of $\eta_{\rm mb}=0.880\pm 0.038$ (see Appendix \ref{sec:mbeff}).
This $4\%$ error in $\eta_{\rm mb}$ is the largest source of systematic error.
The final cube has 1,732 channels with a $0.635\kmps$ channel width.
The root-mean-square noise in $T_{a}^*$ is listed in Table \ref{tab:TPparams}.

We discuss the data reduction of the CO(2-1) data from the TP array in Appendix \ref{sec:redTP21}.

\begin{deluxetable*}{ccccccccc}
\tablecaption{Parameters for Total Power (TP) Array Observations and Calibrations\label{tab:TPparams}}
\tablehead{
\colhead{} & \multicolumn{3}{c}{Observations} & \colhead{} & \multicolumn{2}{c}{Reduction} & \colhead{} & \colhead{Final} \\
\cline{2-4} \cline{6-7}  \cline{9-9}
\colhead{Galaxy} & \colhead{Obs. Period} & \colhead{$T_{\rm sys}$}  & \colhead{$N_{\rm EB}$} &&  \colhead{$\Delta v_{\rm calib}$} & \colhead{$\sigma_{\rm scaling}$} && \colhead{$\Delta T_a^*$}  \\
\colhead{} & \colhead{(20YY-MM-DD)} &\colhead{(K)} & \colhead{} && \colhead{($\kmps$)} & \colhead{(\%)} && \colhead{(mK)}}
\startdata
\colhead{} & \multicolumn{8}{c}{CO(1-0)}  \\
\cline{2-9}
  NGC0628  & 22-10-22 -- 23-03-14 & 110 -- 144 & 35 && 10 & 2.3 && 3.5 \\
  NGC1097  & 23-01-01 -- 23-03-07 &  95 -- 128 & 23 && 10 & 2.2 && 3.3 \\
  NGC1512  & 23-03-25 -- 23-04-09 & 105 -- 146 & 15 && \nodata & \nodata && 4.1 \\
  NGC3351  & 23-01-21 -- 23-02-20 & 117 -- 150 & 17 && 20 & 3.7 && 4.2 \\
  NGC3521  & 23-03-02 -- 23-03-14 &  99 -- 120 & 18 && 10 & 2.1 && 3.6 \\
  NGC3621  & 23-03-18 -- 23-04-01 & 102 -- 131 & 16 && 10 & 2.2 && 3.9 \\
  NGC3627  & 23-04-06 -- 23-04-17 & 105 -- 142 & 23 && 10 & 1.0 && 3.7 \\
  NGC4254  & 23-04-29 -- 23-05-08 &  90 -- 128 & 18 && 10 & 1.5 && 3.5 \\
  NGC4321  & 22-12-29 -- 23-03-04 &  95 -- 132 & 29 && 10 & 2.6 && 3.4 \\
  NGC4536  & 23-04-16 -- 23-04-21 &  86 -- 105 & 11 && 10 & 2.6 && 3.8 \\
  NGC4579  & 23-03-12 -- 23-04-09 & 102 -- 122 & 8  && 20 & 2.4 && 4.6 \\
  NGC4826  & 23-03-04 -- 23-03-22 & 120 -- 150 & 15 && 10 & 3.0 && 4.3 \\
  \cline{1-9}
\colhead{} & \multicolumn{8}{c}{CO(2-1)}  \\
\cline{2-9}
  NGC0628  & 15-01-14 -- 15-09-25 & 64 --  89 &   25 && 10 & 2.5 && 4.3 \\
  NGC1097  & 18-06-01 -- 18-06-25 & 72 -- 105 &   22 && 10 & 2.6 && 3.2 \\
  NGC1512  & 16-09-09 -- 16-09-28 & 64 -- 115 &   16 && 50 & 5.7 && 4.7 \\
  NGC3351  & 16-06-12 -- 16-08-09 & 64 -- 111 &    7 && 10 & 2.6 && 7.1 \\
  NGC3521  & 18-08-25 -- 18-10-18 & 63 --  82 &   16 && 10 & 1.1 && 3.9 \\
  NGC3621  & 18-09-04 -- 18-09-30 & 67 --  87 &   13 && 10 & 0.8 && 4.0 \\
  NGC3627  & 16-08-04 -- 16-08-20 & 56 --  81 &   12 && 10 & 1.2 && 5.5 \\
  NGC4254  & 16-08-09 -- 16-09-15 & 55 --  75 &   16 && 10 & 2.1 && 5.1 \\
  NGC4321  & 16-08-18 -- 16-09-27 & 58 --  90 &   19 && 10 & 2.5 && 5.2 \\
  NGC4536  & 18-07-09 -- 18-08-16 & 70 -- 115 &   18 && 10 & 1.5 && 3.3 \\
  NGC4579  & 18-10-24 -- 19-01-06 & 68 -- 112 &    9 && 10 & 2.6 && 4.2 \\
  NGC4826  & 18-07-13 -- 18-09-23 & 69 -- 108 &    7 && 10 & 0.5 && 4.5 \\
\enddata
\tablecomments{$T_{\rm sys}$ shows the values at the 10 and 90 percentiles in all EBs. $N_{\rm EB}$ is the number of execution blocks (EBs). $\Delta v_{\rm calib}$ is the channel width used for the relative flux calibration among the EBs. $\sigma_{\rm scaling}$ is the standard deviation of the flux scaling factors.
$\Delta T_a^*$ is the RMS noises of native data cubes (channel widths of $0.635\kmps$ and $0.317\kmps$ for CO(1-0) and CO(2-1), respectively).
The TP data of NGC~1512 in CO(1-0) are not sufficiently sensitive for the relative flux calibration, which resulted in a relatively high scatter of $\sigma_{\rm scaling}=5.9$\%.
Therefore, we did not apply the calibration to this data.
}
\end{deluxetable*}

\subsection{12m \& 7m Arrays} \label{sec:redINT}

The CO(1-0) data were also taken with the 12m and 7m arrays in the standard mosaic observation mode.
The visibilities were calibrated with the data reduction scripts provided by the observatory.

\section{Imaging} \label{sec:imaging}

The 12m and 7m array data were imaged with MIRIAD.
We adopted MIRIAD rather than CASA,
because its CLEAN algorithm takes into account the spatially-variable point spread function (PSF).
Without this, the emission is deconvolved with a \textit{wrong} PSF, which could result in an erroneous final image.
This is important particularly (1) for large-scale mosaic data and (2) for combined data from different projects,
as their $uv$ coverage (thus, PSF) could vary significantly among telescope pointings,
and also (3) for heterogeneous array data (e.g., 12m and 7m arrays), as their $uv$ coverages are intrinsically different.
MIRIAD has been used successfully in these cases \citep[e.g., ][]{Koda:2009a, Koda:2011a, Koda:2023a}.

In general, nearly all mosaic observations with ALMA suffer from (3) unless a mosaic coverage is large enough to reach no-emission regions outside the edge of target.
The 7m array typically covers a larger area than the 12m and often detects significant emission outside the 12m coverage, but still inside the 7m coverage.
CASA deconvolves such emission with the 12m+7m combined PSF, not with the proper 7m-alone PSF.
The use of this wrong PSF on the outer emission could also affect the main part of the final image, as the sidelobes of the outer emission are often within the 12m+7m-covered area as well.
Trimming the outer part from imaging does not solve the problem,
because the sidelobes of the trimmed outer emission could still be in the main part.

\subsection{CLEAN} \label{sec:CO10reduction}

The calibrated visibility data from the 12m and 7m arrays were inverted to a 12m+7m dirty map (cube) and beam map.
We adopted the pixel size of 0.25", channel width of $5\kmps$, and robust parameter of +2 (natural weighting).
The velocity coverage of each cube was adjusted to include the full velocity width and surrounding blank channels of each galaxy.
The beam size is listed in Table \ref{tab:12m07mTPcubes}, which is an average over all mosaic pointings in each galaxy.
We applied the CLEAN procedure in three steps to capture bright peaks to faint extended emission and to eliminate negative sidelobes.
The gain parameter was set to 0.05.

The first CLEAN was run down to $1\sigma$ for the entire region without any mask.
This captured most emission from a galaxy, but left the emission underneath the CLEANed emission.
For example, a $5\sigma$ emission peak in a dirty map would appear as a $1\sigma$ emission in the residual map after this CLEAN.
When the emitting region is very extended, as in many galaxies, it would appear as very extended, faint $1\sigma$ emission plateau across the area in the residual map.
This emission is not significant at each point on a map, but it carries a significant total flux collectively over the large area and causes negative sidelobes.
Therefore, this emission needs to be CLEANed as well.

The second CLEAN was run deeply on the dirty map with a mask from the first CLEAN.
The mask was generated from the first cube, by identifying pixels with $>5\sigma$ emission, expanding them to adjacent pixels with $>3\sigma$, and keeping them only when the number of $>3\sigma$ pixels exceeds $>65$ (about an area of one beam), and expanding them further to $2\sigma$.
This mask should include only the emitting areas, and thus, we CLEANed down to $0.5\sigma$ with an option to find only positive emission within the mask.
This step almost completely eliminated negative sidelobes and brought up some faint emission that was previously buried in the negative sidelobes.

The third CLEAN was run to catch the buried emission outside the mask.
We started from the residual map from the second CLEAN, and CLEAN it down to $1\sigma$ without a mask.
The CLEANed map is then added to the map of the CLEANed emission from the second CLEAN.
This produced a final 12m+7m data cube.

The 12m+7m cube was combined with the TP cube with the \textsc{immerge} task (practically, the same as \textsc{feather} task in CASA).
Table \ref{tab:12m07mTPcubes} lists the beam size and root-mean-square (RMS) noise in $5\kmps$ channel for each galaxy.
The RMS noise was calculated in the combined cube of the 12m+7m dirty map and TP cube with \textsc{immerge}.

\begin{deluxetable}{ccccccccccc}
\tablecaption{Parameters of Final 12m+7m+TP Data Cubes\label{tab:12m07mTPcubes}}
\tablehead{
\colhead{} & \multicolumn{3}{c}{Beam} & & \multicolumn{2}{c}{Noise ($1\sigma$)} \\
\cline{2-4} \cline{6-7}
\colhead{Galaxy}   & \colhead{$b_{\rm maj}$} & \colhead{$b_{\rm min}$} & \colhead{P.A.} & & \colhead{$\delta S_{\nu}$} & \colhead{$\delta T_{b}$} \\
\colhead{}   & \colhead{($\arcsec$)} & \colhead{($\arcsec$)} & \colhead{($\arcdeg$)} & & \colhead{($\rm mJy \, bm^{-1}$)} & \colhead{($\rm mK$)}
}
\startdata
NGC0628 & 2.42 & 1.94 & -56.8 && 3.3 & 64 \\
NGC1097 & 2.11 & 1.69 & +89.4 && 2.9 & 76 \\
NGC1512 & 2.23 & 1.70 & +88.4 && 2.5 & 61 \\
NGC3351 & 2.10 & 2.02 & -72.6 && 2.8 & 60 \\
NGC3521 & 2.18 & 1.95 & +88.8 && 3.1 & 67 \\
NGC3621 & 2.16 & 1.64 & +84.7 && 2.9 & 76 \\
NGC3627 & 2.17 & 2.08 & -47.0 && 3.4 & 69 \\
NGC4254 & 2.40 & 1.95 & -49.9 && 3.5 & 69 \\
NGC4321 & 2.17 & 1.95 & -58.9 && 3.2 & 69 \\
NGC4536 & 2.10 & 2.00 & +85.6 && 2.7 & 59 \\
NGC4579 & 2.19 & 1.93 & -51.9 && 3.4 & 74 \\
NGC4826 & 2.44 & 2.02 & -22.4 && 3.9 & 72 \\
\enddata
\tablecomments{
The RMS noise is calculated with the combined cube of the dirty 12m+7m and TP cubes in $5\kmps$ channel, within the area where the sensitivity from primary beam is within 5\% of the best.
}
\end{deluxetable}

\section{Maps} \label{sec:maps}

From the CO(1-0) data cubes, we produced integrated intensity ($I_{\rm CO}$), line-of-sight velocity field ($v_{\rm los}$), and velocity dispersion ($\sigma_{\rm v}$), and peak brightness temperature ($T_{\rm p}$) maps as well as their error maps.

To include only the pixels with emission, we applied a mask to each cube in making the $I_{\rm CO}$, $v_{\rm los}$, and $\sigma_{\rm v}$ maps.
We made the masks by searching for $>3.5\sigma$ peaks in the data cubes, expanding them to $>2.5\sigma$ in space and velocity, and keeping them only if the number of $>2.5\sigma$ pixels exceeds 32, and expanding them further to $1.5\sigma$.
Fainter $<1.5\sigma$ emission likely exists around these masks, and hence, we expanded this mask by about a beam size in space (2" = 8 pixels).

The $I_{\rm CO}$ and $v_{\rm los}$ are the zeroth and first moments from the cube.
The second moment often suffers from noisy low-emission channels even with a mask, and hence, for $\sigma_{\rm v}$, we adopted another approach \citep{Heyer:2001b} and calculated
\begin{equation}
    \sigma_{\rm v} = \frac{1}{\sqrt{2 \pi}} \frac{I_{\rm CO}}{T_{\rm p}}.
\end{equation}
This definition makes $\sigma_{\rm v}$ equal to the second moment when the line profile has a gaussian shape.
The $T_{\rm p}$ map is the peak temperature of the spectrum at each spatial pixel.
We did not apply the mask for the $T_{\rm p}$ map.

\begin{figure*}
  \includegraphics[scale=0.3]{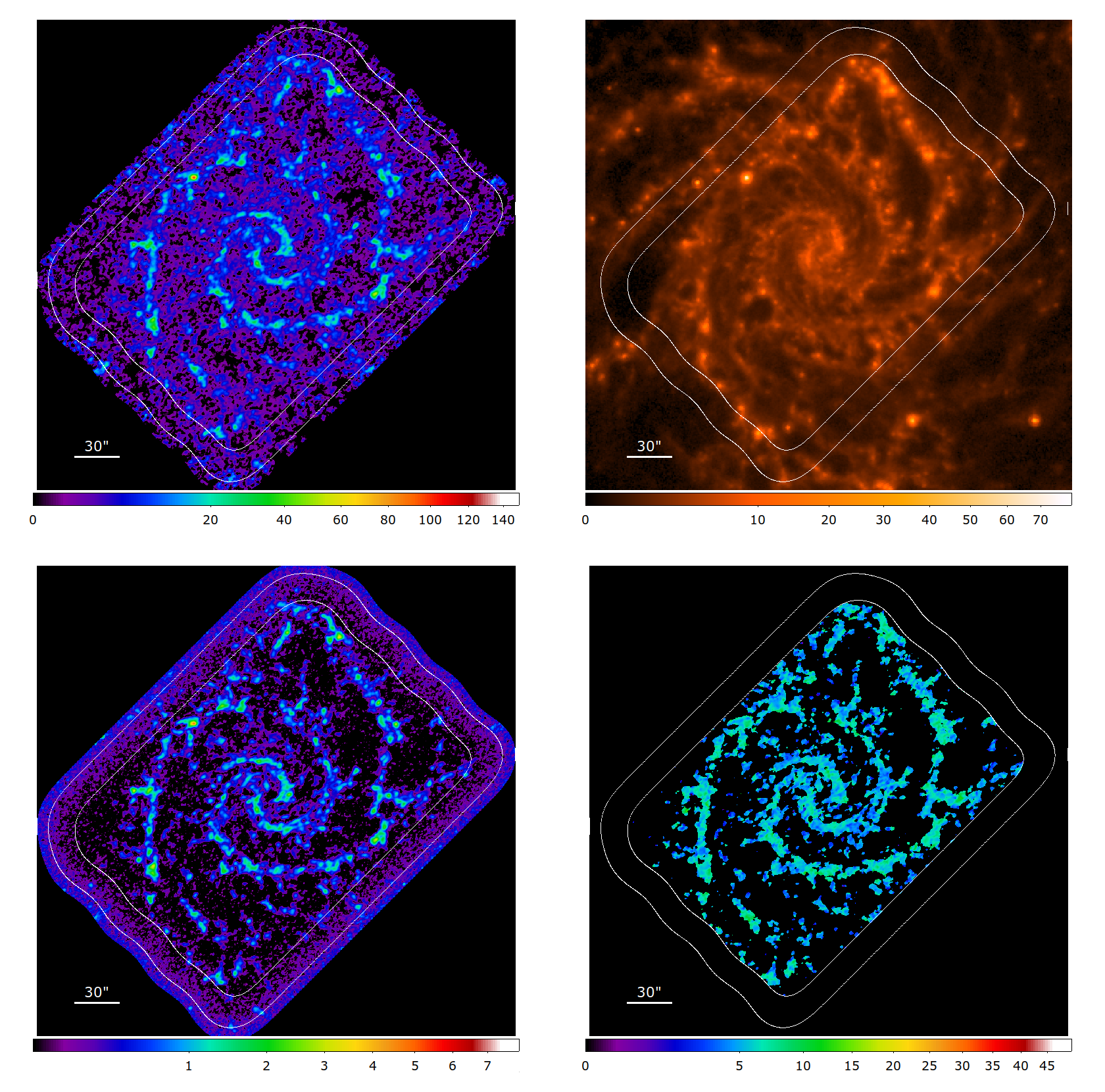}
  \caption{NGC~628. (Top-left) CO(1-0) integrated intensity $I_{\rm CO}$ in $\rm K\cdot\kmps$.
  (Top-right) Spitzer 8$\mu$m image in $\rm MJy /str$.
  (Bottom-left) CO(1-0) peak surface brightness temperature $T_{\rm p}$ in $\rm K$. The colorbar starts from 0.2.
  (Bottom-right) CO(1-0) velocity dispersion $\sigma_{\rm v}$ in $\kmps$.
  The colorbars are in the sqrt scale.
  The white contours show the primary beam attenuation, where the RMS noise becomes 1.1 and 2.0 times the minimum across the mosaic.
}
  \label{fig:moms}
\end{figure*}

Figure Set \ref{fig:moms} compares the $I_{\rm CO}$, Spitzer PAH 8$\mu$m, $T_{\rm p}$, and $\sigma_{\rm v}$ maps for each galaxy.
Figures \ref{fig:all8mic}-\ref{fig:allmom8} compare the 8$\mu$m, optical, $I_{\rm CO}$, $v_{\rm los}$, $\sigma_{\rm v}$, and $T_{\rm p}$ maps of all the galaxies.

\clearpage 

\begin{figure*}
  \figurenum{3b}
  \includegraphics[scale=0.3]{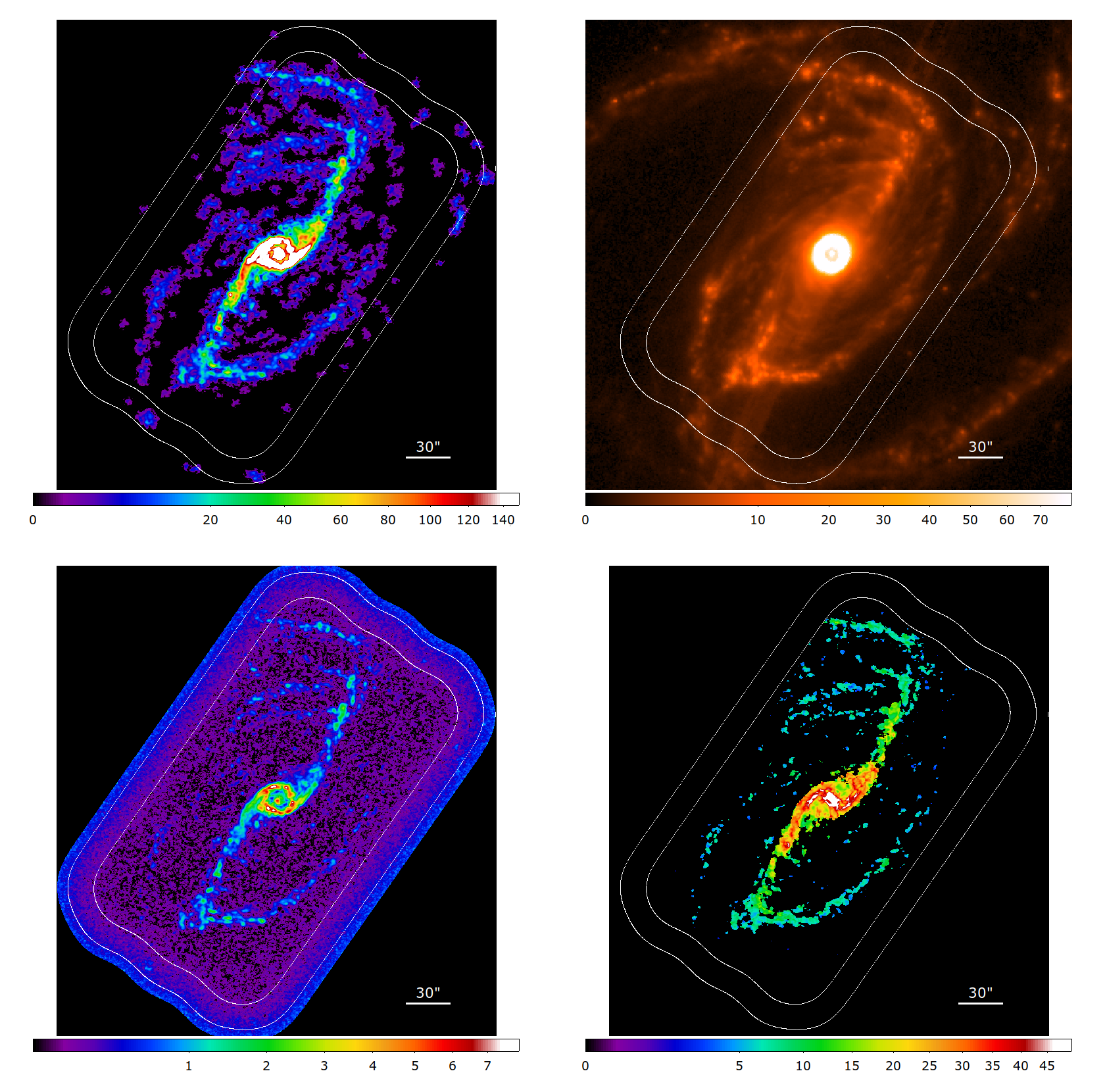}
  \caption{The same as Figure \ref{fig:moms}, but for NGC~1097. }
\end{figure*}

\begin{figure*}
  \figurenum{3c}
  \includegraphics[scale=0.3]{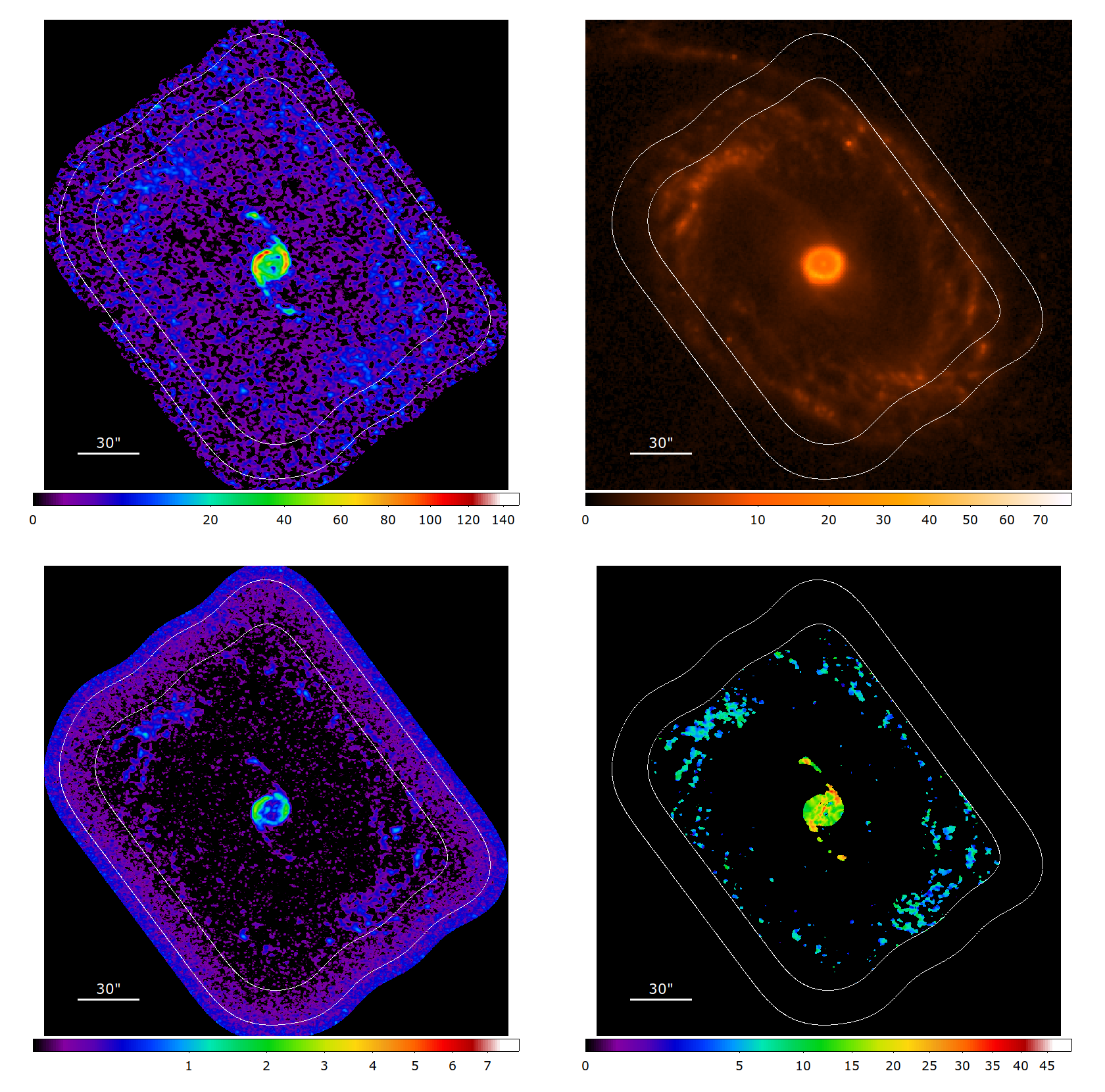}
  \caption{The same as Figure \ref{fig:moms}, but for NGC~1512. }
\end{figure*}

\begin{figure*}
  \figurenum{3d}
  \includegraphics[scale=0.3]{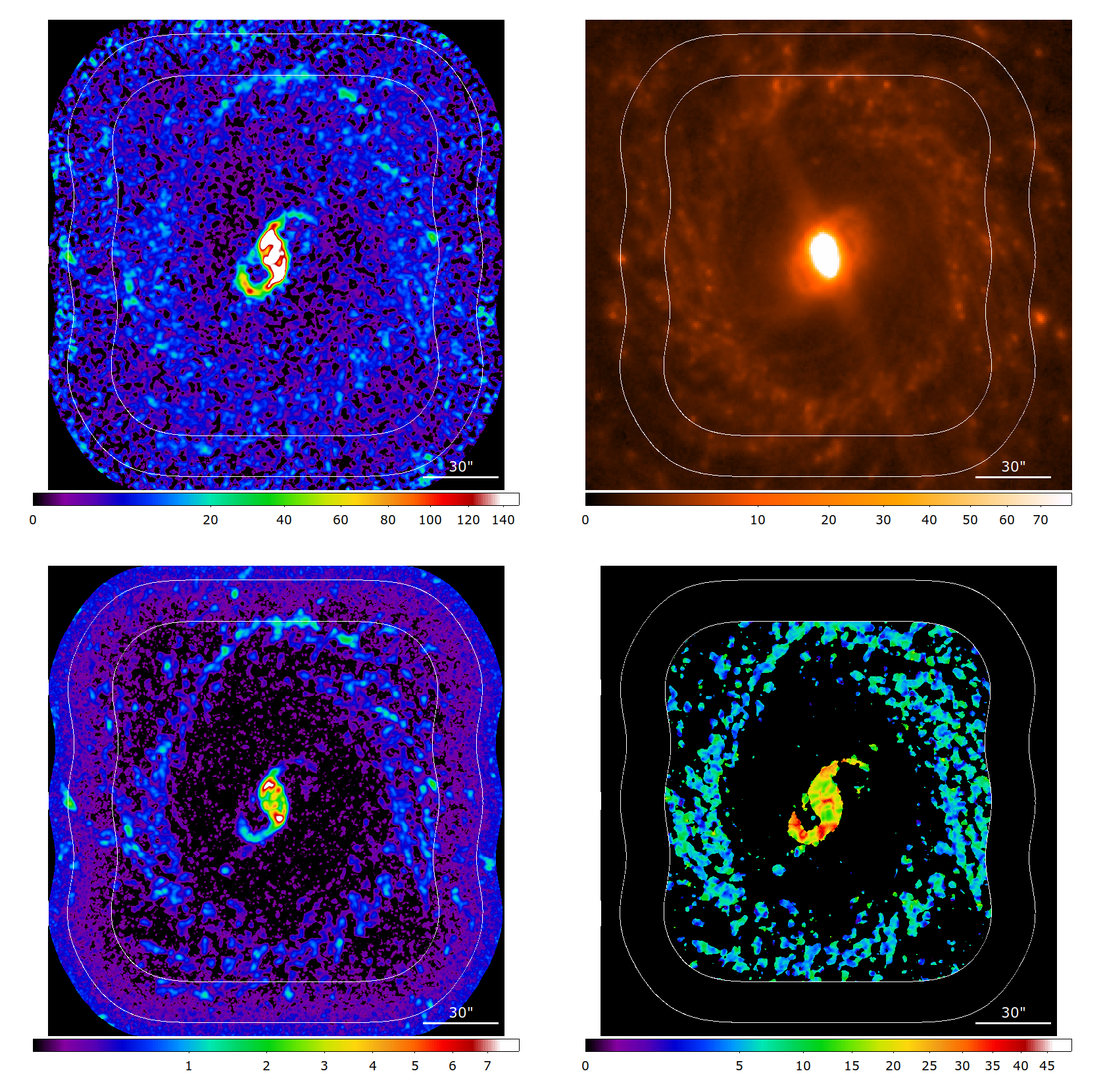}
  \caption{The same as Figure \ref{fig:moms}, but for NGC~3351. }
\end{figure*}

\begin{figure*}
  \figurenum{3e}
  \includegraphics[scale=0.3]{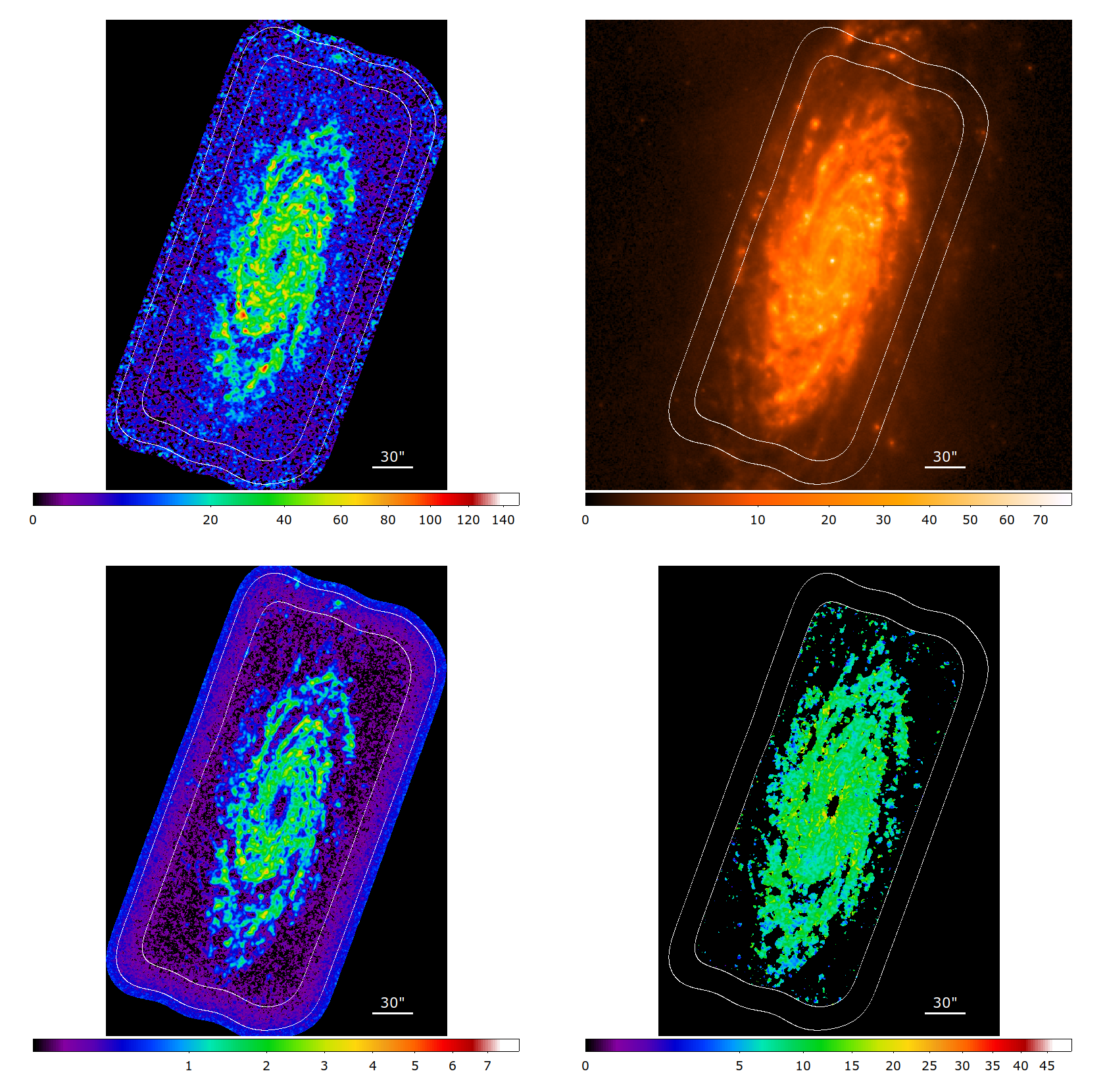}
  \caption{The same as Figure \ref{fig:moms}, but for NGC~3521. }
\end{figure*}

\begin{figure*}
  \figurenum{3f}
  \includegraphics[scale=0.3]{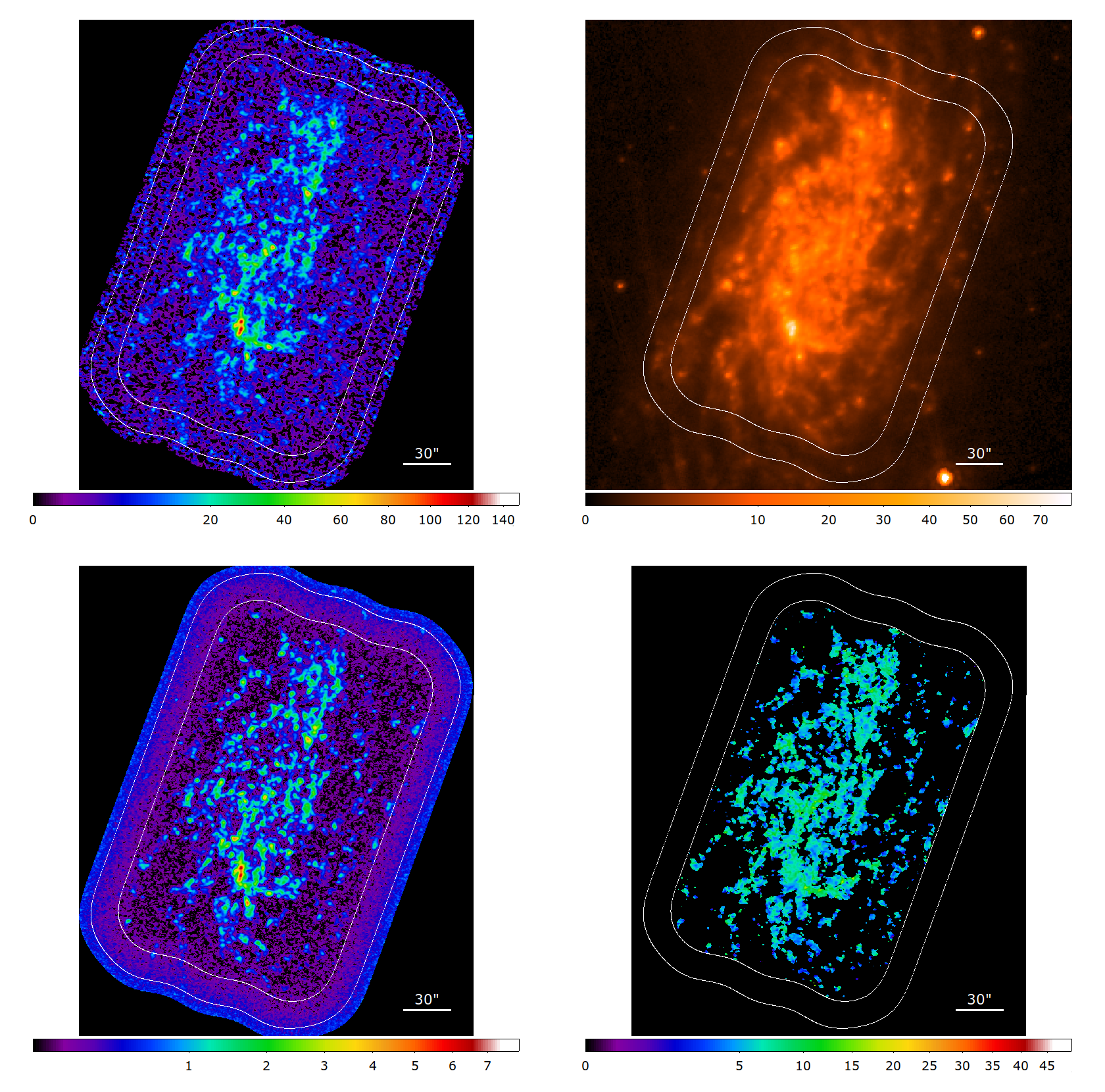}
  \caption{The same as Figure \ref{fig:moms}, but for NGC~3621. }
\end{figure*}

\begin{figure*}
  \figurenum{3g}
  \includegraphics[scale=0.3]{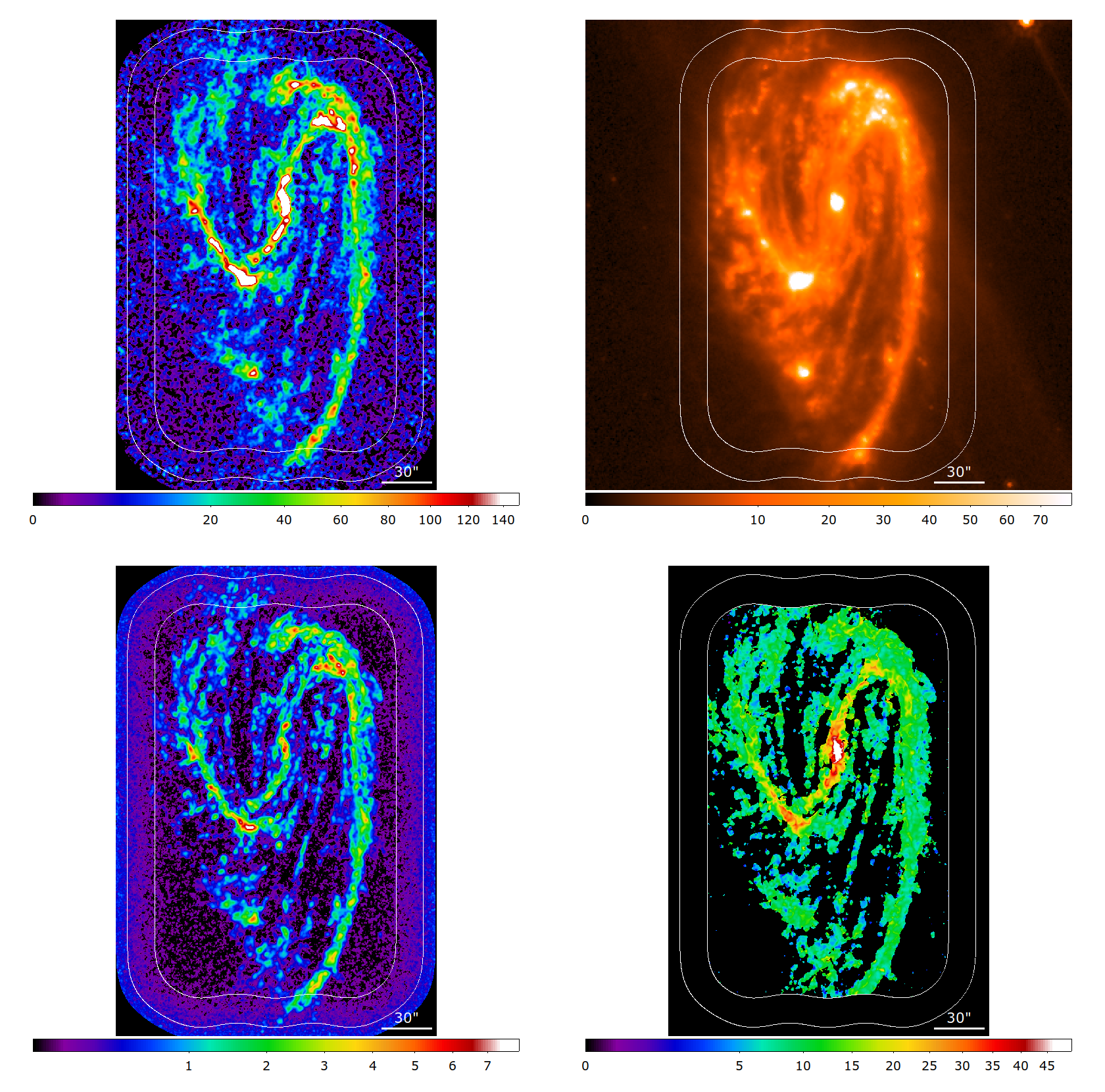}
  \caption{The same as Figure \ref{fig:moms}, but for NGC~3627. }
\end{figure*}

\begin{figure*}
  \figurenum{3h}
  \includegraphics[scale=0.3]{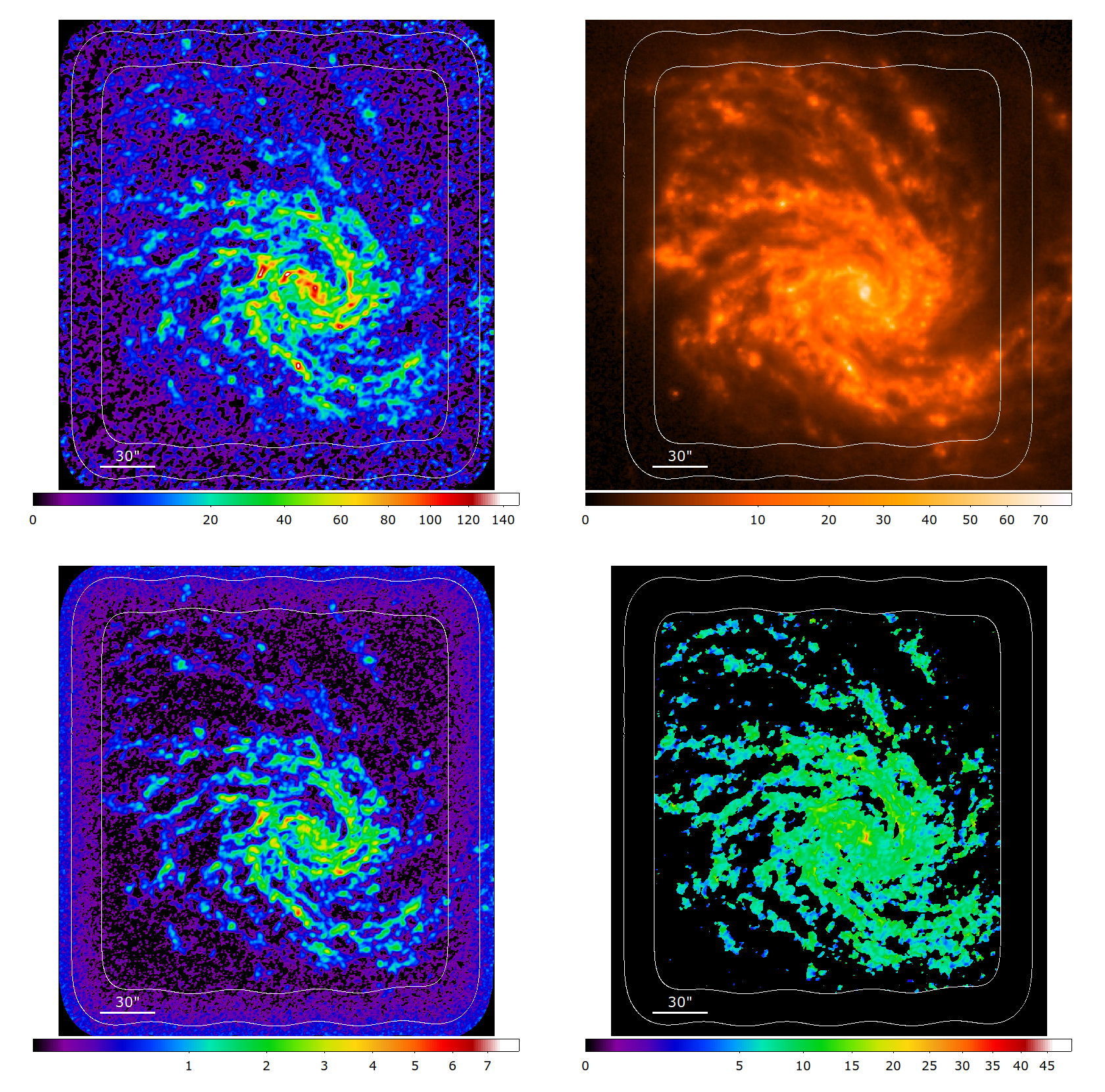}
  \caption{The same as Figure \ref{fig:moms}, but for NGC~4254. }
\end{figure*}

\begin{figure*}
  \figurenum{3i}
  \includegraphics[scale=0.3]{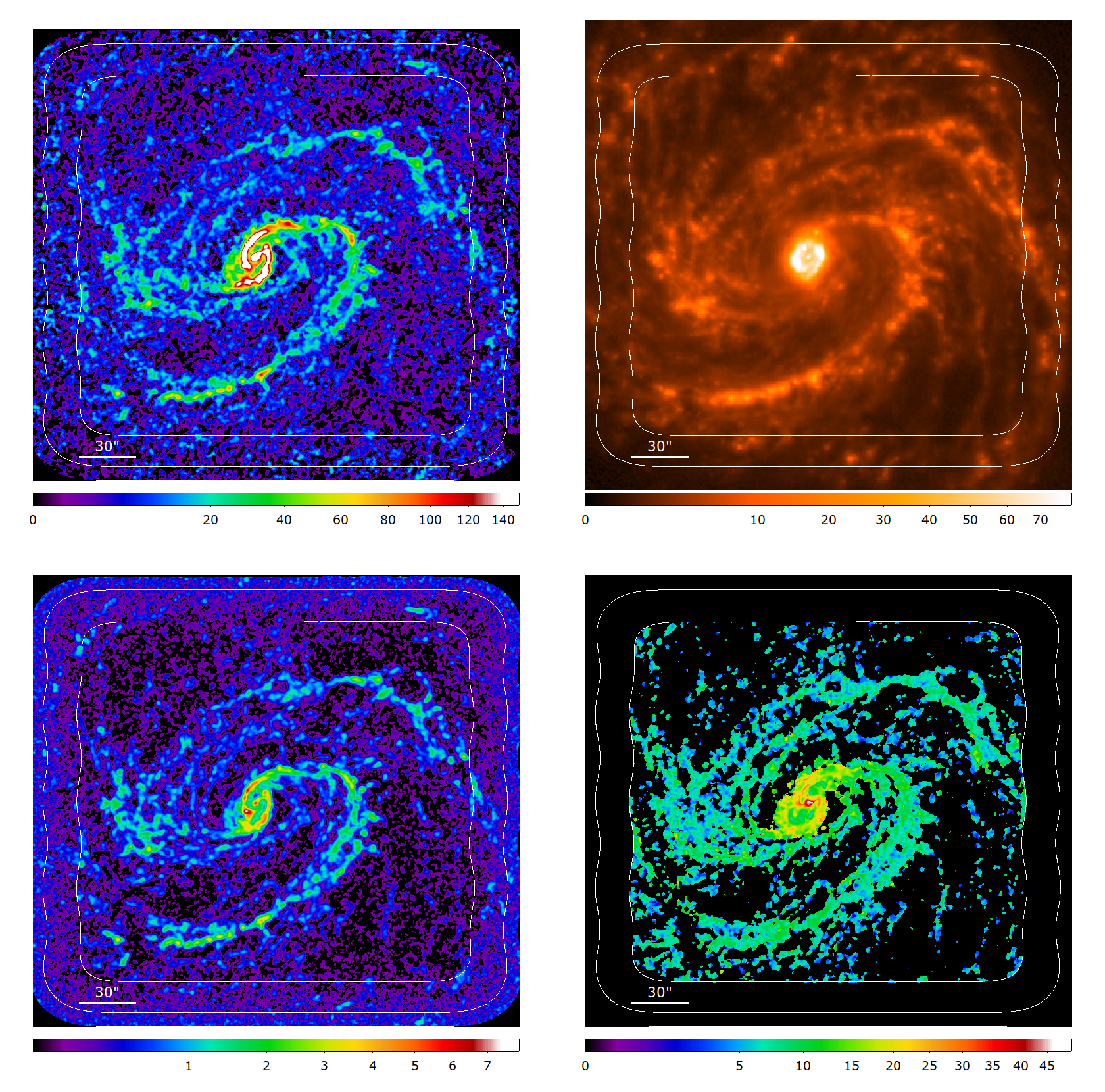}
  \caption{The same as Figure \ref{fig:moms}, but for NGC~4321. }
\end{figure*}

\begin{figure*}
  \figurenum{3j}
  \includegraphics[scale=0.3]{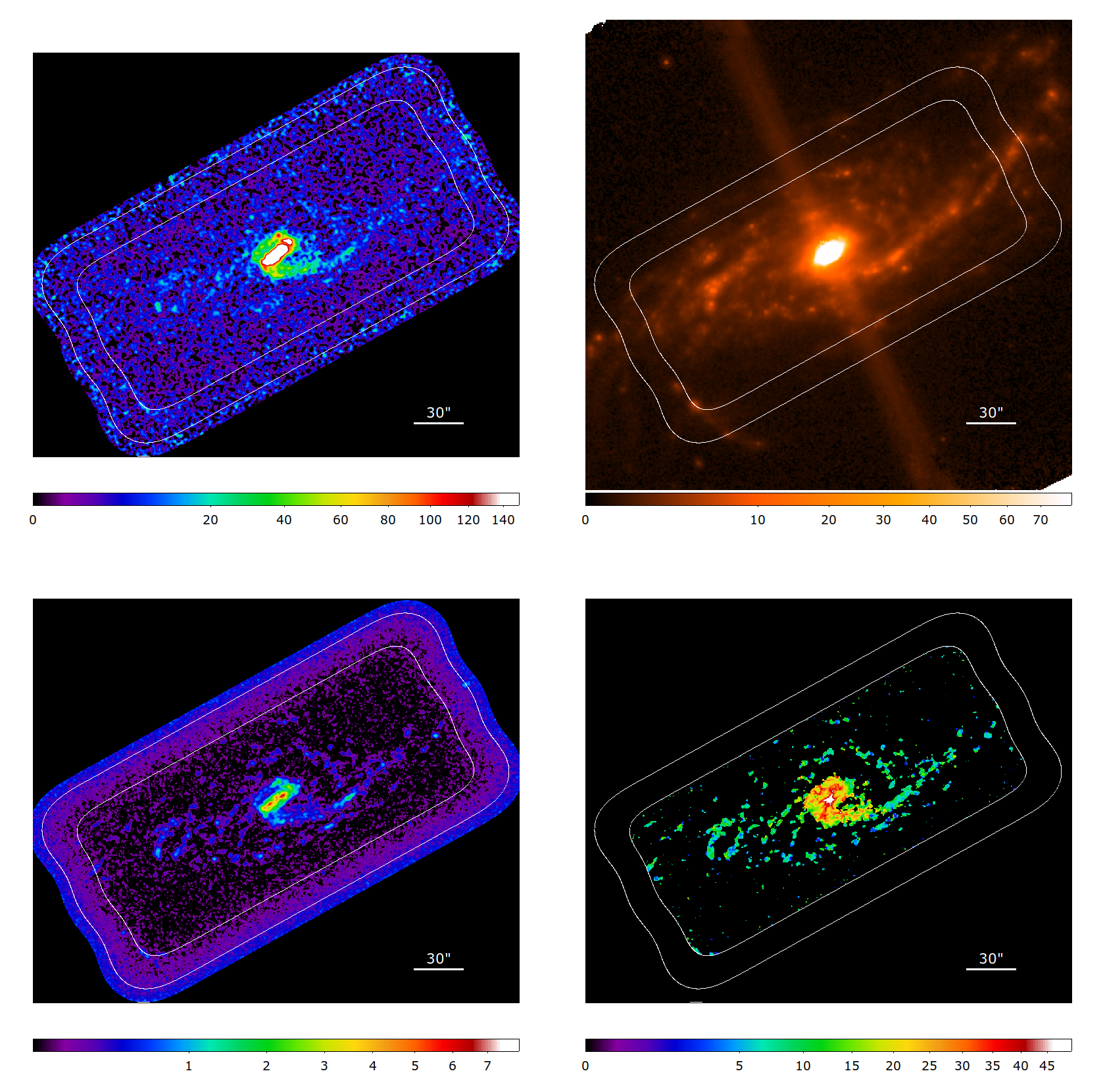}
  \caption{The same as Figure \ref{fig:moms}, but for NGC~4536. }
\end{figure*}

\begin{figure*}
  \figurenum{3k}
  \includegraphics[scale=0.3]{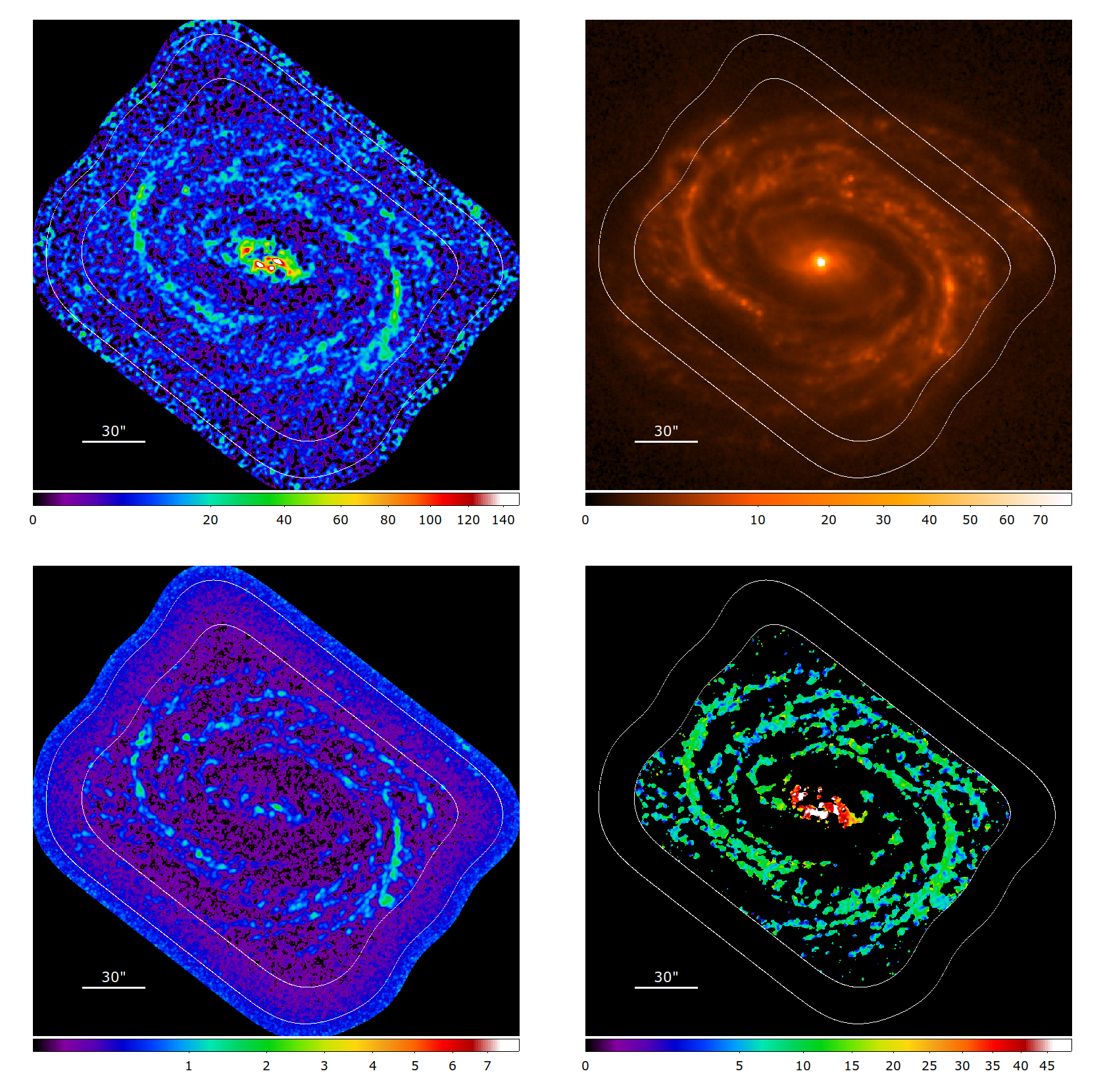}
  \caption{The same as Figure \ref{fig:moms}, but for NGC~4579. }
\end{figure*}

\begin{figure*}
  \figurenum{3l}
  \includegraphics[scale=0.3]{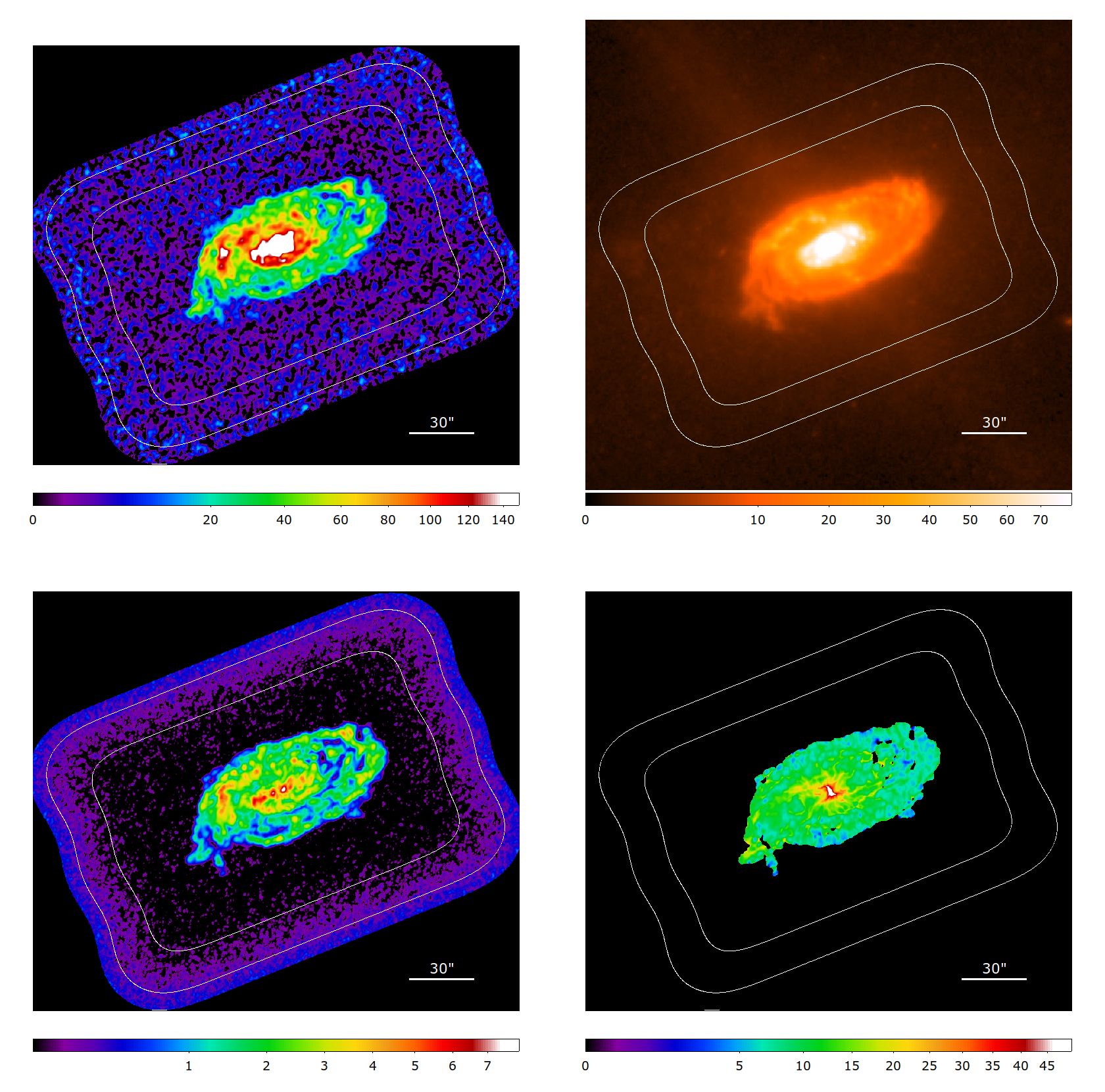}
  \caption{The same as Figure \ref{fig:moms}, but for NGC~4826. }
\end{figure*}

\setcounter{figure}{3}
\begin{figure*}[t]
\begin{center}
\includegraphics[scale=0.2, angle=90]{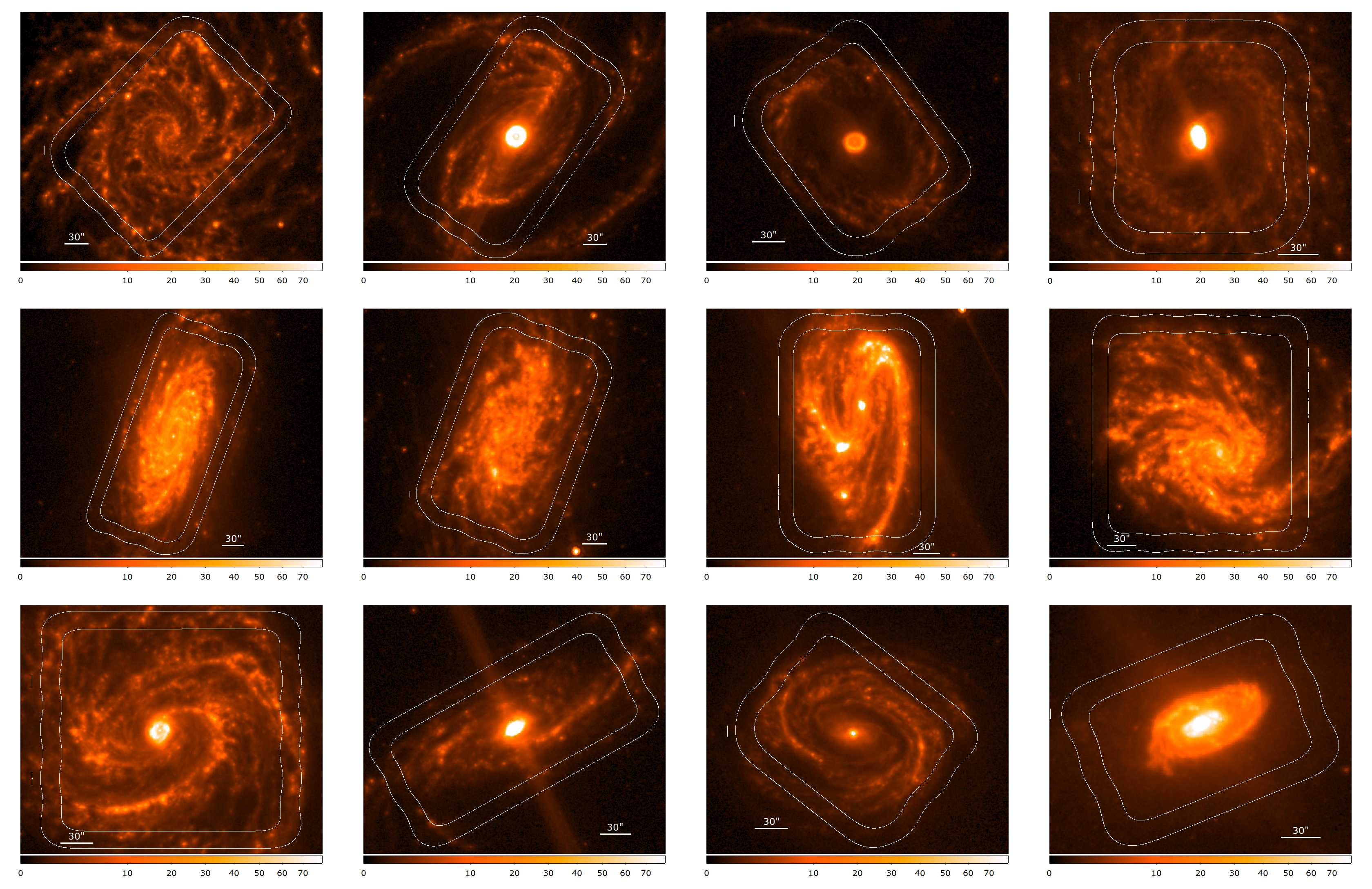}
\caption{The Spitzer $8\mu$m images in $\rm MJy/str$. The ``sqrt" intensity scaling is used.}
\label{fig:all8mic}
\end{center}
\end{figure*}

\begin{figure*}[t]
\begin{center}
\includegraphics[scale=0.2, angle=90]{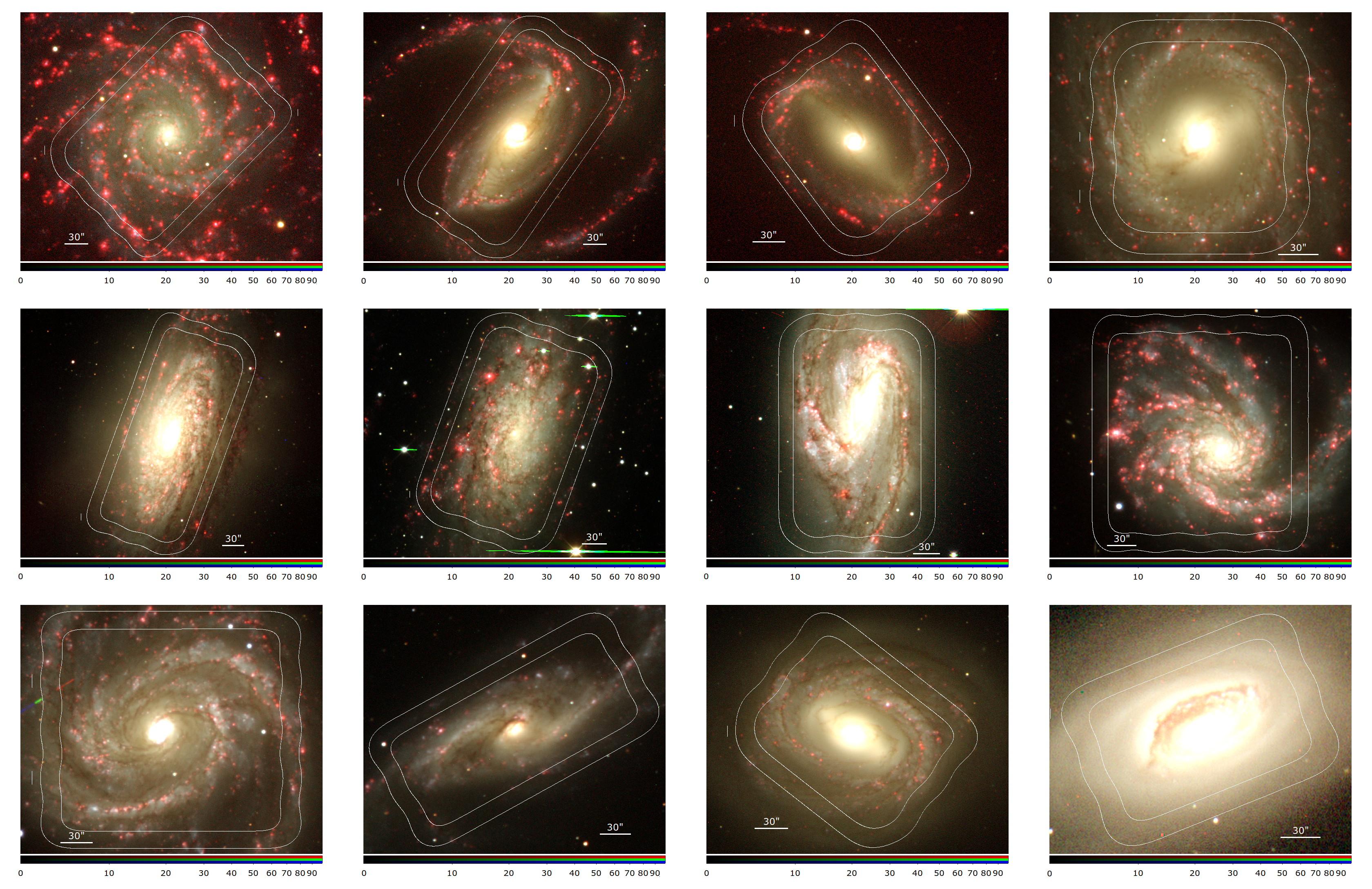}
\caption{Optical pseudo-color images with H$\alpha$ narrow band (red), V band (green), and B band (blue).}
\label{fig:alloptical}
\end{center}
\end{figure*}

\begin{figure*}[t]
\begin{center}
\includegraphics[scale=0.2, angle=90]{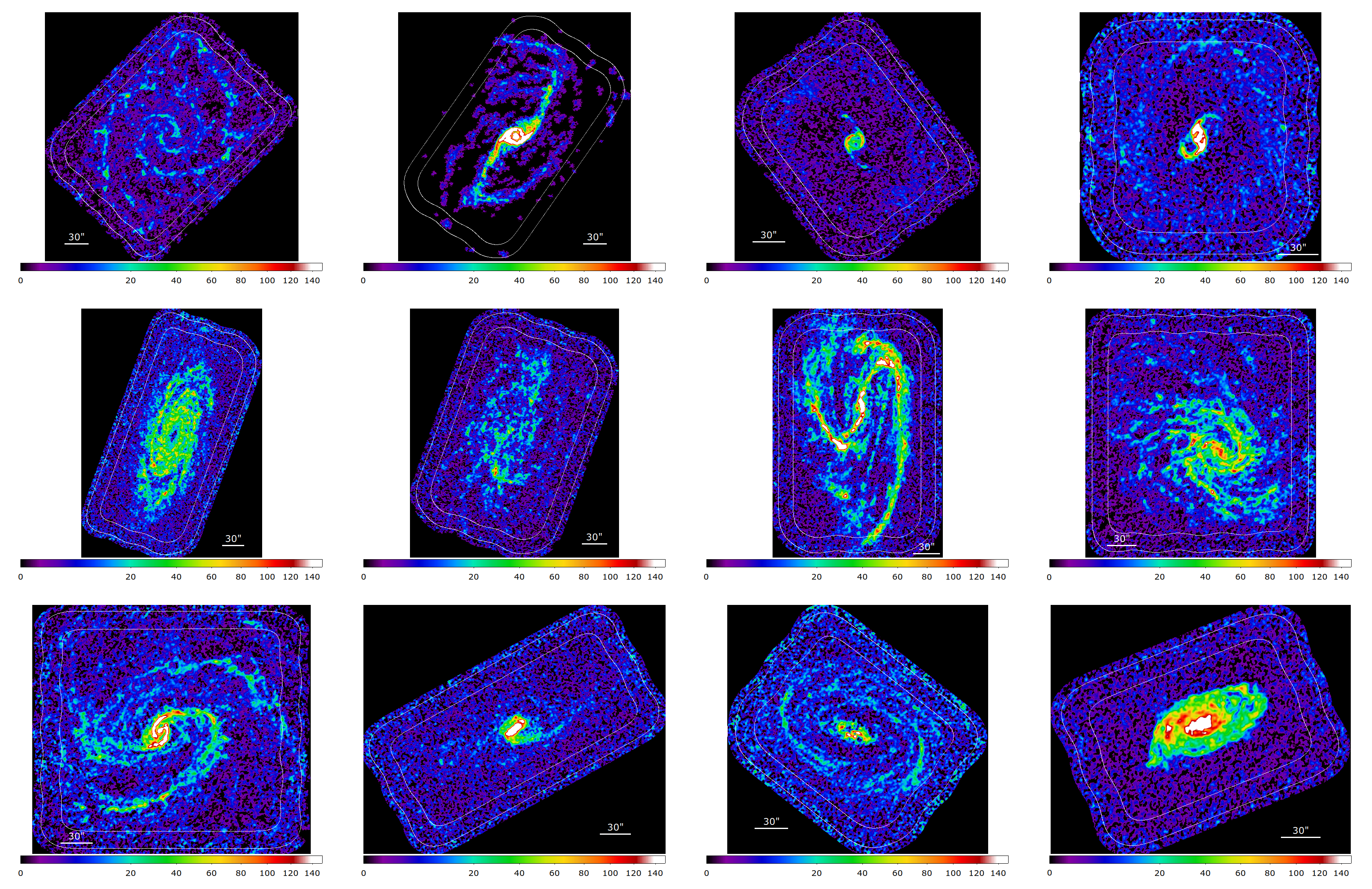}
\caption{The CO(1-0) integrated intensity ($I_{\rm CO}$) maps in $\rm K\cdot \kmps$ in the ``sqrt" intensity scaling.
The white contours are where the RMS noise increases to 1.1 and 2.0 times the minimum in the maps due to primary beam attenuation.}
\label{fig:allmom0}
\end{center}
\end{figure*}

\begin{figure*}[t]
\begin{center}
\includegraphics[scale=0.2, angle=90]{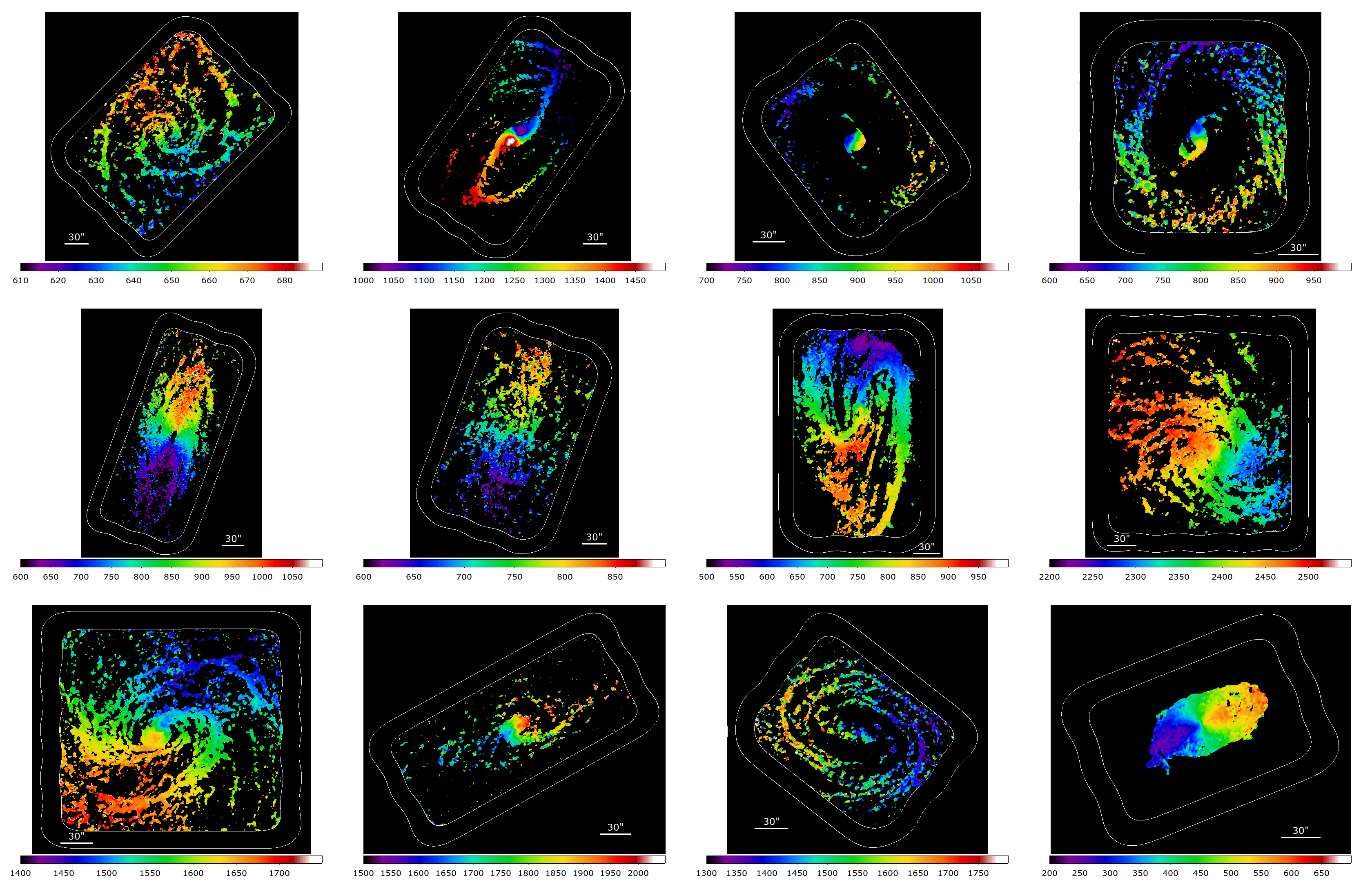}
\caption{The CO(1-0) line-of-sight velocity field ($v_{\rm los}$) maps in $\kmps$. The white contours are where the RMS noise increases to 1.1 and 2.0 times the minimum in the maps due to primary beam attenuation.}
\label{fig:allmom1}
\end{center}
\end{figure*}

\begin{figure*}[t]
\begin{center}
\includegraphics[scale=0.2, angle=90]{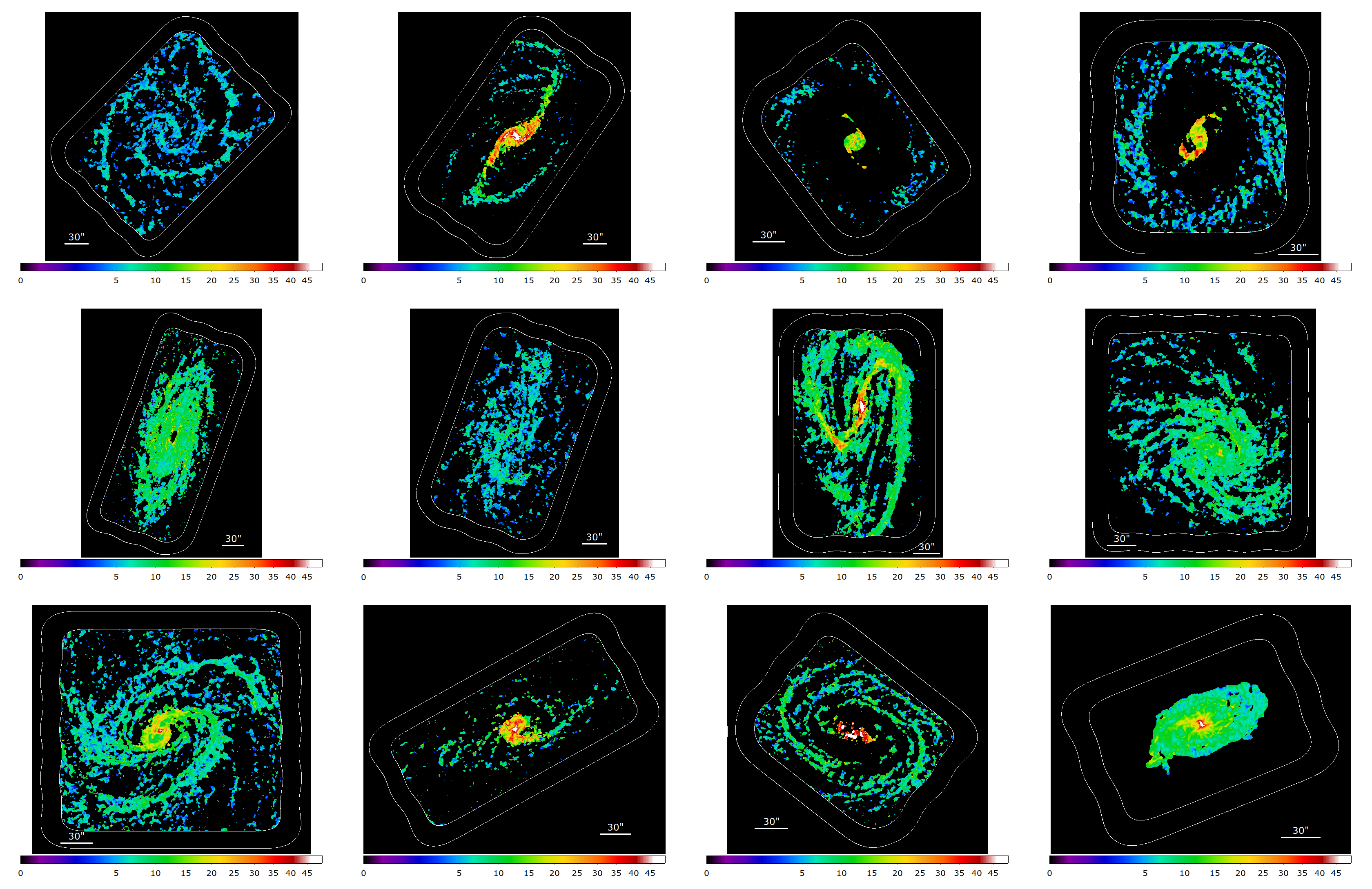}
\caption{The CO(1-0) velocity dispersion ($\sigma_{\rm v}$) maps in $\kmps$. The white contours are where the RMS noise increases to 1.1 and 2.0 times the minimum due to primary beam attenuation.}
\label{fig:allmom3}
\end{center}
\end{figure*}

\begin{figure*}[t]
\begin{center}
\includegraphics[scale=0.2, angle=90]{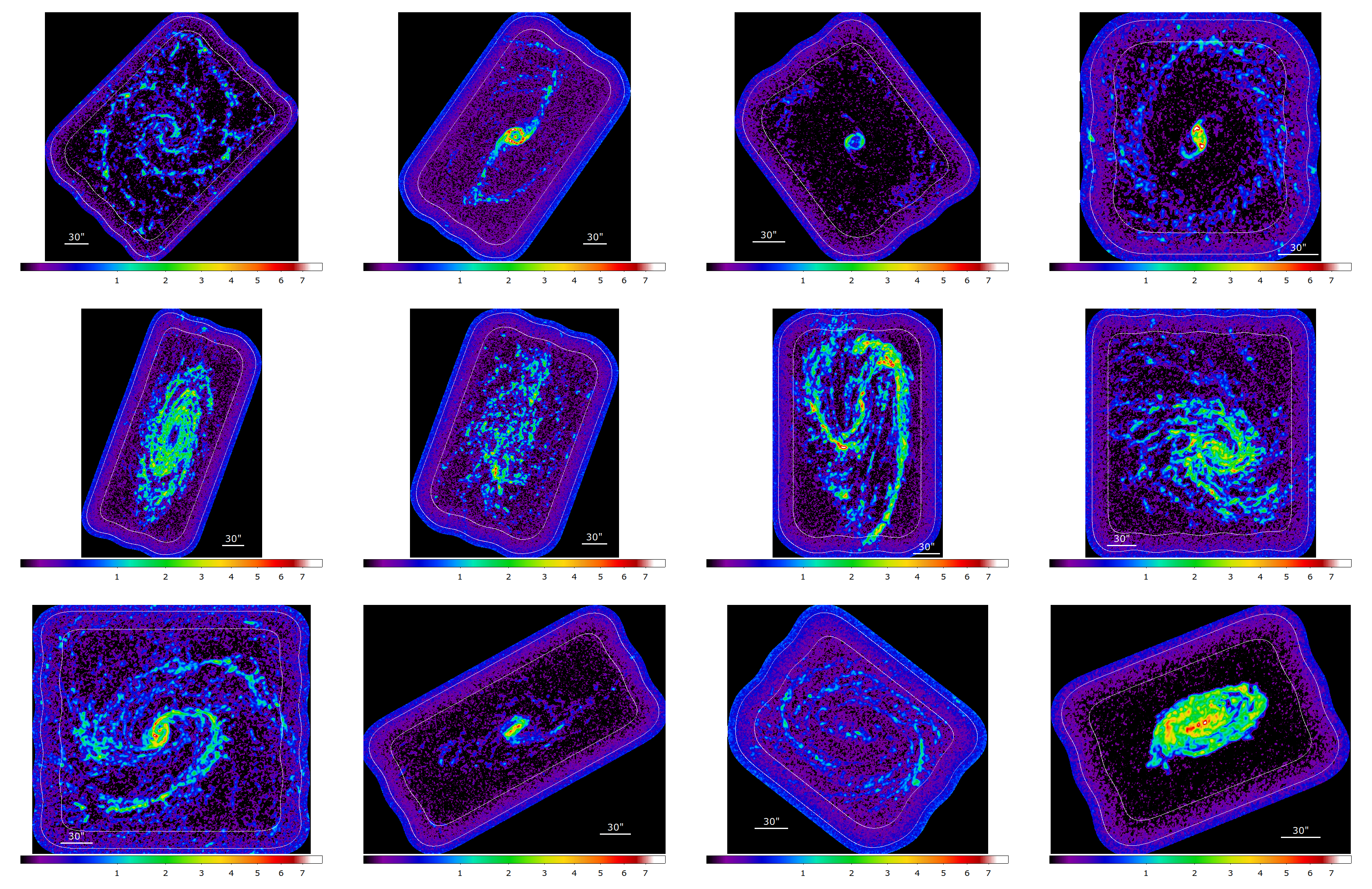}
\caption{The CO(1-0) peak brightness ($T_{\rm p}$) maps in $\rm K$ in the ``sqrt"  scaling. The colorbar starts from 0.2~K. The white contours are where the RMS noise increases to 1.1 and 2.0 times the minimum in the maps due to primary beam attenuation.}
\label{fig:allmom8}
\end{center}
\end{figure*}

\section{Results}\label{sec:results}

This paper presents an overview of the FACTS survey and data reduction.
Here, we present the reduced data to qualitatively check that the final data make astrophysical sense.
Subsequent papers present scientific analyses and discussions \citep[e. g., ][ for initial results]{Komugi:2025a, Lee:2026a}.

\subsection{Comparisons of CO(1-0) and PAH}

The imaging operation could potentially cause artifacts.
For a sanity check, we confirm morphological similarities and differences of CO(1-0) and PAH emissions.
The first two panels of Figure Set \ref{fig:moms} show the $I_{\rm CO}$ and PAH 8$\mu$m emissions of each galaxy.
The CO and PAH emissions trace the interstellar medium in different phases,
and hence, we expect similarities, as well as differences, in their distributions.

The figures clearly show the morphological similarities and spatial correlations between CO and PAH.
Obviously, PAH cannot be excited if the gas, and hence the PAH molecules, is absent.
It is more likely to appear brighter when the gas is abundant and brighter in CO(1-0).
In addition, the PAH excitation requires ultraviolet (UV) photons, which are produced by young massive stars formed in molecular clouds.
These astrophysical considerations suggest the spatial correlations between CO(1-0) and PAH.
Therefore, the observed similarities reassure the integrity of our imaging.
Most faint structures in one emission visually show their counterparts in the other emission.

In addition to their similarities, differences are also expected from astrophysical considerations.
CO is excited by CO-H$_2$ collisions in molecular clouds, while PAH is excited by the photoelectric effect induced by UV radiation, predominantly in photodissociation regions \citep{Hollenbach:1999a}.
The UV photons cannot penetrate into the molecular clouds due to their high opacity,
and therefore, the CO and PAH emissions naturally come from different regions.
This explains the large intrinsic scatters in their flux comparisons \citep{Sandstrom:2023b, Leroy:2023a, Leroy:2023b}.
In the FACTS images (Figure Set \ref{fig:moms}), some of the CO-bright gas ridges along the bars are, entirely or partially, faint in PAH (most clearly, NGC~1097, 1512, 3627, and 4321; \citealt{Kim:2026a} also found a similar trend with CO(2-1)).
This makes sense, as the general deficiency of star formation along the bar ridges has been known \citep[e.g., ][]{Downes:1996a, Momose:2010a}, which can also be seen in Figure \ref{fig:alloptical}, where many of the bars do not show much H$\alpha$ emission (red).
PAH excitation requires UV from star formation, and the mere presence of molecular gas (CO emission) is not enough for the excitation.

Therefore, both the observed morphological similarities and differences in the CO(1-0) and PAH emission distributions are consistent with the expectations from the astrophysical considerations.
This assures that the CO(1-0) imaging are performed properly at first glance.

\section{Summary} \label{sec:summary}

This paper presents its design, sample, observations and data reduction of the FundAmental CO(1-0) Transition Survey (FACTS) of nearby galaxies at $\lesssim 100\pc$ resolutions with ALMA.
The sample of 12 galaxies is drawn from the PHANGS CO(2-1) survey, selecting all the overlaps with the samples of the Spitzer SINGS and Herschel KINGFISH surveys, except one galaxy whose redshifted CO(1-0) frequency is outside the ALMA's optimal range.
FACTS observes the same spatial areas as PHANGS, covering the inner parts of the galactic disks.
The combination of the FACTS CO(1-0) and PHANGS CO(2-1) data allows us to analyze the physical conditions of molecular gas, using the CO 2-1/1-0 ratio ($R_{21}$), as a function of galactic structures, dynamics, and SF activity.
Higher $R_{21}$ suggests higher CO excitations, suggesting higher densities ($n_{\rm H_2}$) and kinetic temperatures ($T_{\rm k}$) of the underlying molecular gas.
FACTS also finds the limitations of the excited CO(2-1) transition as a tracer of molecular gas mass.

We qualitatively confirmed the morphological similarities between the CO(1-0) maps and PAH $8\mu$m images from Spitzer.
The PAH emission often illuminates the presence of gas although it does not completely trace the molecular gas mass.
Their similarities ensure that our data reduction produced astrophysically reasonable data.
Obviously, the CO and PAH excitation mechanisms are different (collisional vs photo-electric excitations, respectively), and their detailed emission distributions are naturally different.
Indeed, we often find the differences along the gas ridges in the bars, showing CO but not much PAH emission.
This is expected, as SF is known to be suppressed along the bars, and hence, not as much UV photons are available for the PAH excitation there.
Therefore, both the similarities and differences suggest that the final CO(1-0) data make astrophysical sense at the first glance.

The companion papers have already shown early results from FACTS and revealed the systematic variations of $R_{21}$ as a function of galactic structures \citep{Komugi:2025a, Lee:2026a}.
$R_{21}$ is often very high in the central kpc regions, declines along the gas ridges in bar structures, increases around the bar ends, and fluctuates up and down along spiral arms.
These structure-dependent variations suggest that large-scale galactic structures and dynamics control molecular gas physical conditions, evolution, and star formation.
$R_{21}$ also increases in the vicinities of star-forming regions.
Therefore, care must be taken when the CO(2-1) emission is compared to SF activity, as its emissivity increases, and hence, the mass-to-light ratio -- equivalently, CO(2-1)-to-H$_2$ conversion factor -- decreases, as a function of the SF activity.
These initial results from FACTS are consistent with those from the case studies of NGC~1300 \citep{Maeda:2022a}, NGC~1365 \citep{Egusa:2022a}, NGC~3627 \citep{denBrok:2023a}, and the full disk of M83 \citep{Koda:2025a}.
Therefore, the FACTS sample can draw general conclusions.
The CO(1-0) data will be released to the public at the end of the survey.

\clearpage 

\begin{acknowledgments}
This paper makes use of the following ALMA data:
ADS/JAO.ALMA\#2022.1.00360.S. 
ALMA is a partnership of ESO (representing its member states), NSF (USA) and NINS (Japan), together with NRC (Canada), MOST and ASIAA (Taiwan), and KASI (Republic of Korea), in cooperation with the Republic of Chile. The Joint ALMA Observatory is operated by ESO, AUI/NRAO and NAOJ.
The National Radio Astronomy Observatory is a facility of the National Science Foundation operated under cooperative agreement by Associated Universities, Inc.
This research has made use of the NASA/IPAC Extragalactic Database (NED),
which is operated by the Jet Propulsion Laboratory, California Institute of Technology,
under contract with the National Aeronautics and Space Administration.
JK acknowledges support from NSF through grants AST-2006600 and AST-2406608, and also from STScI through grant HST-GO-17747.001-A.
F.M. is supported by JSPS KAKENHI grant No. JP23K13142 and JP23K20035. S.K. is supported by JSPS KAKENHI grant No. JP25K07371.
\end{acknowledgments}

\vspace{5mm}
\facilities{ALMA, NED}

\software{
MIRIAD \citep{Sault:1995a, Sault:1996a},
CASA \citep{CASATeam:2022a},
astrometry.net \citep{Lang:2010a}}

\clearpage
\appendix

\section{Main Beam Efficiencies of the ALMA Total Power Array} \label{sec:mbeff}

The conversion coefficients, $C_{\rm Jy/K}$,  from $T_{a}^*$ to Jy are monitored by the observatory
\citep[][\url{https://asa.alma.cl/science/jy-kelvins/history/}]{Kneissl:2023a}.
A strong continuum source, either planet or quasar, is mapped by the OTF technique.
ALMA uses quasars in Band 3 for CO(1-0), and Uranus in Band 6 for CO(2-1).
The measured $T_{a}^*$ are compared with its model/known flux in Jy to derive $C_{\rm Jy/K}$.

This coefficient corresponds to the main beam efficiency $\eta_{\rm mb}$
via the equation
\begin{equation}
    \eta_{\rm mb} = \frac{2 k_{\rm b} \Omega_{\rm TP}}{\lambda^2} \frac{1}{C_{\rm Jy/K}},
\end{equation}
where $k_{\rm b}$ is the Boltzmann constant, $\Omega_{\rm TP}$ is the effective beam area,
and $\lambda$ is the observing wavelength.

\begin{figure*}[h]
\begin{center}
\plottwo{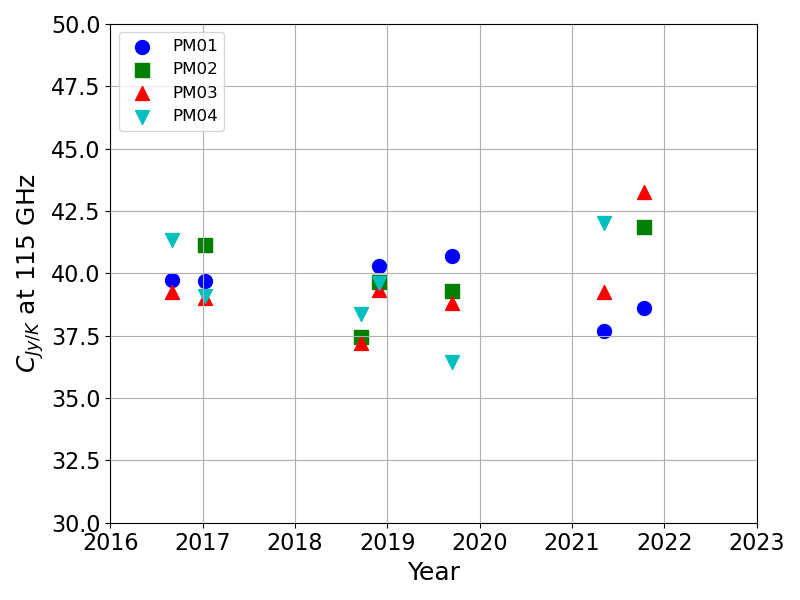}{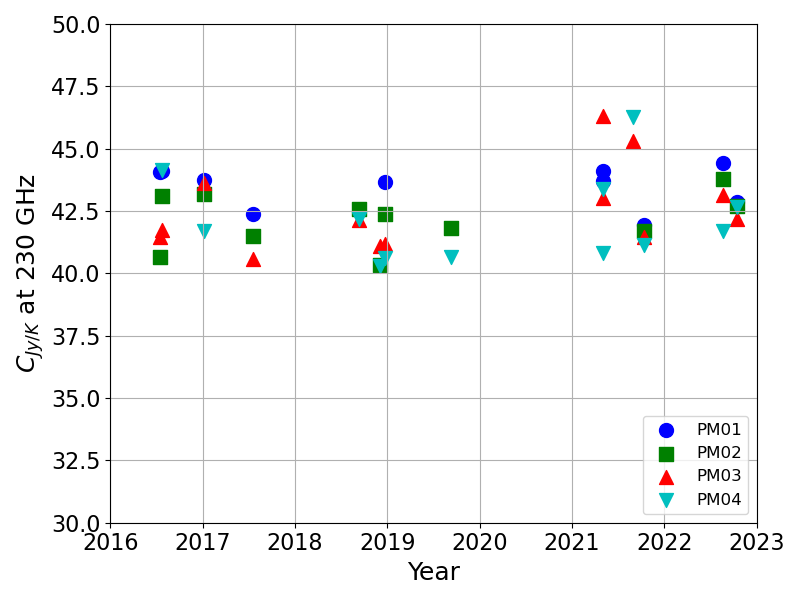}
\caption{The $T_{a}^{*}$-to-Jy conversion coefficient, $C_{\rm Jy/K}$, around 115 and 230~GHz for the four Total Power dishes of ALMA.}
\label{fig:cjypk}
\end{center}
\end{figure*}

Figure \ref{fig:cjypk} shows the coefficients measured at the CO(1-0) and CO(2-1) frequencies (115 and 230 GHz) in 2016-2023 for the four ALMA TP antennas. Despite some fluctuations, the coefficients remain approximately constant over time. We therefore adopt the average values as constant $C_{\rm Jy/K}$.

The FWHM of the effective TP beam is $56.6\arcsec$ at the CO(1-0) frequency
and $28.3\arcsec$ at the CO(2-1) frequency.
For Year 2016 to 2023, $C_{\rm Jy/K}$ is on average around $C_{\rm Jy/K}=39.7 \pm 1.7\,\rm Jy/K$ at 115~GHz
and $42.6 \pm 1.5\,\rm Jy/K$ at 230~GHz.
They translate to $\eta_{\rm mb}=0.880 \pm 0.038$ for CO(1-0)
and $\eta_{\rm mb}=0.820 \pm 0.029$ for CO(2-1).

Note that this $\eta_{\rm mb}$ could be split into the forward efficiency $F_{\rm eff}$ and effective beam efficiency $B_{\rm eff}$ as $\eta_{\rm mb}=B_{\rm eff}/F_{\rm eff}$ \citep{Dahmen:1997a}.
This $B_{\rm eff}$ is sometimes called ``the main beam efficiency" as well \citep[e.g., ][]{Schuster:2007a}, because it is the areal fraction of the main beam over the full beam including sidelibes.

\section{Data Reduction of Total Power CO(2-1) Data}\label{sec:redTP21}

FACTS uses the archival CO(2-1) data primarily from PHANGS \citep{Leroy:2021b} for CO 2-1/1-0 line ratio studies \citep{Komugi:2025a, Lee:2026a}.
We discuss the data reduction of the TP component as it is done together with the CO(1-0) data (Section \ref{sec:redTP}).
The rest of the CO(2-1) data reduction is discussed in \citet{Lee:2026a}.

The raw data were downloaded from the ALMA archive.
They also employed the OTF technique in a single scan direction
and obtained multiple EBs for each galaxy (see Table \ref{tab:TPparams}).
The ALMA observatory restricted a field coverage of TP in one EB
to only a small field of up to a 150-pointing mosaic area with the 12-m array.
Hence, seven galaxies were split into two adjacent fields with an overlap of 56" width.
The rest, NGC 628, 1512, 3351, 4579, and 4826, were mapped as a single field.
The band and channel widths of the ACA correlator were 1~GHz and 244~kHz, respectively.
($1{,}300\kmps$ and $0.317\kmps$, respectively,  at the CO(2-1) frequency of 230.538~GHz).

The data were calibrated and reduced in the same way as in Section \ref{sec:redTP}.
We also made the correction for atmospheric effects \citep{Sawada:2021a},
most importantly for removing the prominent O$_3$ line at 229.575 GHz.
This line overlaps significantly with the redshifted CO(2-1) line emission of some target galaxies
(e.g., NGC 1097 and 4579).
This method adopts the atmospheric transmission model \citep{Pardo:2001a}
to compute the radiation temperature and opacity of the atmosphere,
and calculates the differential of the telluric line contributions
between ON and OFF positions after the standard ON-OFF calibration.
The efficacy of this method is confirmed in our data for the galaxies whose line emission does not overlap with the prominent telluric lines.
This correction makes the spectral baseline cleaner/flatter
and helps avoiding unnecessary errors in spectral baseline subtraction.
Table \ref{tab:TPparams} lists $T_{\rm sys}$, $N_{\rm EB}$, $\Delta v_{\rm scaling}$, and $\sigma_{\rm scaling}$
for CO(2-1).

The final data cubes has 3,464 channels with a channel width of $0.317\kmps$.
The root-mean-square noise in $T_a^*$ is listed in Table \ref{tab:12m07mTPcubes}.
We used a main beam efficiency of $\eta_{\rm mb}=0.820 \pm 0.029$ to convert this to $T_{\rm mb}$ (see Appendix \ref{sec:mbeff}).

\bibliography{ms}{}
\bibliographystyle{aasjournal}

\end{document}